\pdfoutput=1
\documentclass[aps,twocolumn,nofootinbib]{revtex4-1}

\usepackage{graphicx}
\usepackage{color, amsmath, bm}
\usepackage[dvipsnames]{xcolor}
\usepackage[hidelinks]{hyperref}
\usepackage{natbib}
\usepackage{amsfonts}
\usepackage{physics}

\begin{document}

\title{Chiral tuning of the Tavis-Cummings model to protect geometric phases against dissipation}
\author{Ali Martin Zynda}
\email[Contact author: ]{a.martinzynda@df.uba.ar}
\author{Paula I. Villar}
\author{Fernando C. Lombardo}
\affiliation {Departamento de F\'\i sica {\it Juan Jos\'e
Giambiagi}, FCEyN UBA Facultad de Ciencias Exactas y Naturales,
Ciudad Universitaria, Pabell\' on I, 1428 Buenos Aires, Argentina.}
\affiliation{\it Instituto de F\'\i sica de Buenos Aires (IFIBA), CONICET}

\begin{abstract}

The geometric phase of an open quantum system is usually fragile, since the environment tends to make it drift away from its unitary value. In the Jaynes-Cummings model, however, it has been observed that this does not happen when the atom and the cavity are on resonance, and the structural reason for it has remained unclear. In this work we look for that reason in a more general setting, with many identical emitters coupled to a cavity with a Kerr nonlinearity and interacting with each other through Ising and dipole-dipole terms. Each sector with a fixed number of excitations and a fixed total spin behaves like a chain, in which the bare energies depend quadratically on the number of excited emitters. Two conditions on the parameters are therefore enough to make all these energies equal, for any number of emitters, and the chain then acquires a chiral symmetry. The symmetry singles out a family of states that the dynamics never leaves, and on which the geometric phase can only be zero or $\pi$. We show that this remains true when the system loses energy to a zero-temperature environment. Dissipation deforms the trajectory and changes its speed, but it cannot take the state out of the protected family: it can only change when the phase jumps from one value to the other, or, for states with weight on several modes, remove some of the jumps. For states of the family built from a single pair of eigenstates with opposite energies, the jumps are only slightly shifted, and the open and closed phases are identical except in the short intervals between them. We confirm this with full master-equation simulations and work out the case of two emitters in detail, where it also becomes clear that the protection is lost for initial states outside the family.
\end{abstract}
\maketitle


\section{Introduction}

Hybrid light-matter systems constitute a central platform in modern quantum technologies, as they combine long-lived atomic degrees of
freedom with highly controllable bosonic modes. In particular, cavity and circuit quantum electrodynamics (QED) enable coherent
interactions between ensembles of few-level systems (qubits) and quantized electromagnetic fields, providing a versatile setting for
quantum information processing, quantum simulation, and engineered open quantum dynamics \cite{haroche2006exploring,Blais2021}. In the
multi-emitter regime, the Tavis-Cummings model (TCM) \cite{tcm_original} provides the natural description of collective light-matter
interactions, giving rise to collective phenomena that have no counterpart in single-emitter settings \cite{Dicke1954,Shore1993}, and it
has been realized in both cavity and circuit QED \cite{Fink_2009,knight2024}.

Geometric phases (GPs) \cite{Berry1984,Pancha1956,Mukunda1993b} provide a global characterization of quantum evolution that depends only
on the path traced by the state in projective Hilbert space. Due to their geometric nature, such phases can display a degree of
robustness against certain types of noise, which has motivated their use in geometric and holonomic quantum computation
\cite{Zhang_2023,Zanardi1999,Sjoqvist_2012,Rus2025}. For open systems, the kinematic approach  \cite{Tong2004,Mukunda1993a} assigns the GP of an initially pure state to the eigenvector of the density matrix whose eigenvalue is initially one. Using this definition, it has been observed that the GP of the Jaynes-Cummings model (JCM) becomes insensitive to the environment under resonance
conditions \cite{Viotti_2021,Viotti_2024}, and that this robustness extends to the nonlinear JCM \cite{Zynda2026}. These results were explained geometrically, in terms of the trajectory followed by the state, but a structural reason for
why the robustness appears, and for which parameters, was missing.

This work identifies that reason. The mechanism relies on a symmetry that is well known in other contexts. Antiunitary symmetries of non-Hermitian Hamiltonians have been classified systematically \cite{Kawabata2019,Ashida2020}, and the fact that a real structure of the Hamiltonian restricts a geometric phase to 0 or $\pi$ is a classic result, from conical intersections in molecules \cite{Herzberg1963} to the Zak phase of chiral chains \cite{Zak1989,SSH1979}. In the quench dynamics of chiral systems, a related symmetry quantizes a dynamical topological invariant built from Pancharatnam phases \cite{Budich_2016}. The contribution of this work is to identify such a symmetry in the dissipative nonlinear TCM with $N$ emitters, to find the conditions on the parameters under which it holds, and to show that the mechanism remains valid for the geometric phase in presence of an open system. The symmetry belongs to the Hamiltonian, and it appears only when the parameters are tuned to the chiral condition. Even then, not every state benefits from it: only the states of a particular family, which have to be prepared on purpose, keep a binary phase. Under these conditions the environment cannot make the phase drift, and its only effect is to change when the phase jumps between its two allowed values. This slip is almost unnoticeable for states built from a single pair of eigenstates with opposite energies.

This work is organized as follows. In Sec.~\ref{sec:tc_model} the model and its block structure are presented, together with the analogy with the SSH
chain. In Sec.~\ref{sec:gp_closed} it is shown how the chiral symmetry restricts the GP to two values in the closed system, and in
Sec.~\ref{sec:open_system} that this restriction survives the interaction with a zero-temperature environment. In
Sec.~\ref{sec:N2} the two-emitter case is studied in detail. There, all quantities can be written in closed form, the mechanism can
be visualized, and the fate of initial states outside the protected family can be seen explicitly. Sec.~\ref{sec:conclusions} summarizes the results. Technical
details are collected in the appendices.

\section{Model and chiral structure}\label{sec:tc_model}

Consider an ensemble of $N$ identical emitters interacting with each other and with a single common bosonic mode, for example the electromagnetic
field inside a cavity,

\begin{equation}
    \begin{aligned}
        \hat H_{D} = & \omega_q \hat S_z + \omega_c \hat a^\dagger \hat a +\chi (\hat a^\dagger \hat a)^2 + 2g(\hat a + \hat a^\dagger)\hat S_x \\
        &+ J \sum_{i<j} \hat \sigma_z^{(i)} \hat \sigma_z^{(j)} + 2k \sum_{i<j} (\hat \sigma_+^{(i)} \hat \sigma_-^{(j)} + \text{h.c.}),
    \end{aligned}
\end{equation}
where $\hat S_a=\frac{1}{2}\sum_i \hat\sigma_a^{(i)}$ ($a=x,y,z$) are the collective spin operators, $\hat S_\pm=\hat S_x \pm i \hat S_y$, $\hat a$ ($\hat a^\dagger$)
is the annihilation (creation) operator of the bosonic mode, $\omega_q$ ($\omega_c$) is the qubit (photon) frequency, $\chi$ is the Kerr nonlinearity of
the cavity, $g$ is the coupling strength, $J$ is the Ising-type interaction strength, and $k$ is the dipole-dipole coupling between emitters. The factor
$2$ in the coupling term is chosen so that $g$ is the single-emitter coupling, since $2\hat S_x=\sum_i\hat\sigma_x^{(i)}$. These parameters
depend on the system under study: for example, a cavity-QED implementation \cite{haroche2006exploring,berman1994cavity} may give access to one parameter range, while a circuit-QED one \cite{Blais2021,Fink_2009} may give access to a different one. Moreover,
these parameters are effective, in the sense that they depend on the specific implementation. This is the well-known Dicke Hamiltonian \cite{Dicke1954},
with added Kerr, Ising and dipole terms.

Similar emitter and mode frequencies, $\omega_q \sim \omega_c$, together with $g\ll\omega_q,\omega_c$, allow the counter-rotating terms to be averaged out, as is customary in the rotating-wave approximation (RWA).
Additionally, a time-dependent unitary transformation into a frame rotating at the cavity frequency, $R=\exp(-i\omega_c(\hat n + \hat S_z)t)$, leaves the
Hamiltonian depending only on the detuning $\Delta=\omega_q-\omega_c$. The result is the Tavis-Cummings Hamiltonian \cite{tcm_original}

\begin{equation}\label{eq:H_tcm}
    \begin{aligned}
        \hat H = & \Delta \hat S_z + \chi(\hat a^\dagger \hat a)^2 + g(\hat a \hat S_+ + \hat a^\dagger \hat S_-) + J \sum_{i<j} \hat \sigma_z^{(i)} \hat \sigma_z^{(j)} \\
        &+ 2k \sum_{i<j} (\hat \sigma_+^{(i)} \hat \sigma_-^{(j)} + \text{h.c.}),
    \end{aligned}
\end{equation}
with nonlinear Kerr, Ising and dipole terms. Note that, with this convention, $\hat S_z$ has eigenvalue $M=m-N/2$ on a state with $m$ excited emitters, so that $\Delta\hat S_z$ assigns an energy $\Delta$ to each excited emitter.

\subsection{Block structure and bare energies}

This Hamiltonian has at least two symmetries. Since the counter-rotating terms have been neglected, the excitation number commutes with the Hamiltonian,
$[\hat H, \hat N] =0$, where $\hat N = \hat N_{cav} + \hat N_{at} = \hat a^\dagger \hat a + \hat S_z+N/2$ is the total excitation number.
As usual, ordering the basis according to the eigenvalues of $\hat N$ block-diagonalizes the Hamiltonian. The second symmetry is the total spin
$\hat S^2 = \hat S_x^2+\hat S_y^2+\hat S_z^2$: since all emitters are identical spin-1/2 particles and the $J$ and $k$ interactions are all-to-all and uniform, these terms can be
written entirely in terms of collective operators (see Appendix \ref{app:hamiltonian_action}),
\begin{equation}\label{eq:collective_JK}
    \begin{aligned}
        J\sum_{i<j}\hat\sigma_z^{(i)}\hat\sigma_z^{(j)} &= J\left(2\hat S_z^2-\frac{N}{2}\right),\\
        2k\sum_{i<j}(\hat\sigma_+^{(i)}\hat\sigma_-^{(j)}+\text{h.c.}) &= 2k\left(\hat S^2-\hat S_z^2-\frac{N}{2}\right).
    \end{aligned}
\end{equation}
It is easy to check that $[\hat S_\pm,\hat S^2]=[\hat S_z,\hat S^2]=0$, so that the whole Hamiltonian commutes with $\hat S^2$. This means that the total
spin basis $\ket{S,M} \otimes \ket{n-M-N/2}$ further block-diagonalizes the Hamiltonian into sub-blocks inside the larger excitation blocks. Note that
the photon number inside the block depends on $M$ and $N$, since the number of excitations must be conserved.

Consider now the action of the Hamiltonian on the states in a block of fixed excitation number and spin. Let $\ket{\phi_m}\equiv\ket{S,M,n-m}=\ket{S,M,n-M-N/2}$
be a state in the $n$-th excitation block, with $m=M+N/2$ a site index, $\max(0,N/2-S)\leq m \leq \min(n,N/2+S)$, that counts the excited emitters.
Applying each term of the Hamiltonian explicitly (see Appendix \ref{app:hamiltonian_action}), one finds the on-site energy

\begin{equation}
    \begin{aligned}
        \varepsilon_m & = m^2 ( \chi - 2(k-J) ) + m (\Delta -2 n \chi + 2N(k-J)) \\
                      & - \Delta \frac{N}{2} + \chi n^2 +\frac{J}{2}N(N-1) \\ 
                      & + 2k (S(S+1)-\frac{N}{2}(\frac{N}{2}+1)),
    \end{aligned}\label{eq:on_site_energy}
\end{equation}
and the hopping amplitude $\bra{\phi_{m+1}}\hat H\ket{\phi_{m}}$,
\begin{equation}\label{eq:hopping}
    \xi_m=g\sqrt{\left(S-m+\frac{N}{2}\right)\left(S+m-\frac{N}{2}+1\right)(n-m)}.
\end{equation}
This means that
the fixed $n$ and $S$ blocks are themselves tridiagonal, with on-site energies $\varepsilon_m$ on the diagonal and exchange amplitudes $\xi_m$ on the
upper and lower diagonals. Note that the hopping amplitudes are real, and that the total spin $S$ enters the on-site energy \eqref{eq:on_site_energy}
only through the constant term: the coefficients of $m$ and $m^2$ are the same in every spin sector. This will be important in what follows.

The number of states in each block is $d_{n,S}=\min(2S+1,\,n-N/2+S+1)$, and each value of $S$ appears with multiplicity
$\binom{N}{N/2-S}-\binom{N}{N/2-S-1}$, the number of independent spin multiplets with that total spin. Blocks with $d_{n,S}=1$, such as the singlet
$S=0$ for even $N$, have no dynamics: they are dark states of the collective coupling.

\subsection{TCM as a collection of chains}\label{sec:ssh}

\begin{figure}[t]
    \centering
    \includegraphics[width=\linewidth]{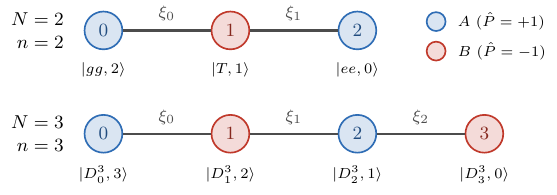}
    \caption{Symmetric-sector chains for $N=2$, $n=2$ ($d=3$) and $N=3$, $n=3$ ($d=4$), with sites labeled by $m$ and hopping $\xi_m$, 
    Eq.~\eqref{eq:hopping}. Blue: sublattice $A$ ($\hat P=+1$); red: sublattice $B$ ($\hat P=-1$).}
    \label{fig:chain}
\end{figure}

Looking at the tridiagonal form of the Hamiltonian, it is possible to draw an analogy with a chain with on-site energy $\varepsilon_m$ and hopping term
$\xi_m$, Eq.~\eqref{eq:hopping}. The whole Hamiltonian can then be thought of as many independent chains that do not communicate with each other,
each chain being one of the diagonal blocks of the Hamiltonian. Note that the spin representation makes it possible to count
how many chains the whole system has. For simplicity, consider the totally symmetric sector with $S=\frac{N}{2}$; this is a chain of $d=\min(N,n) + 1$ sites,
where $\ket{\phi_m}=\ket{D^N_m}\otimes\ket{n-m}$ with $\ket{D^N_m}$ the Dicke state \cite{Dicke1954} with $m$ excitations, and the hopping amplitude simplifies to
$\xi_m=g\sqrt{(m+1)(N-m)(n-m)}$. Fig.~\ref{fig:chain} shows two cases. First, two emitters with two excitations are analogous to a three-site chain. The states in this chain are the symmetric states with $S=1$; the fourth state, with $S=0$, is decoupled from them and is not shown in the figure. Second, the figure shows the symmetric sector of three emitters with three excitations. Again, the full subspace is larger, but the sectors with different spin are decoupled from each other, and the highest-spin sector, $S=3/2$, is a four-site chain.
To further develop the chain analogy, observe that the exchange term $\hat a \hat S_+ + \text{h.c.}$ swaps one spin excitation for one photon, changing the parity of
the spin state. In this sense, the parity operator $\hat P = (-1)^{\hat N_{at}}$, with $\hat N_{at}=\hat S_z+N/2$ the number of excited emitters, alternately labels each site with $\pm1$;
in the $\ket{\phi_m}$ basis $\hat P$ is diagonal, $\hat P \ket{\phi_m} = (-1)^m\ket{\phi_m}$. Up to an irrelevant global sign, $\hat P=(-1)^N\prod_{i=1}^N \hat \sigma_z^{(i)}$.

This is analogous to an SSH chain \cite{SSH1979}, since $\hat P$ splits the chain into two sublattices, $A$ ($m$ even) and $B$ ($m$ odd), and the hopping term connects $A$ to $B$, i.e. the chain is bipartite. In the symmetric sector, where the chain starts at $m=0$, $\dim A = \lceil d/2 \rceil $ and
$\dim B = \lfloor d/2 \rfloor$, whereas for $S<N/2$ the chain starts at $m=N/2-S$, and which sublattice is larger depends on the parity of that first site. 

It is worth noting that the light-matter exchange term is the only term of $\hat H$ that changes $\hat N_{at}$, and therefore the only one that
anticommutes with $\hat P$. All the other terms, $\Delta \hat S_z$, $\chi(\hat a^\dagger \hat a)^2$, Ising ($J$) and dipole-dipole ($k$) commute with $\hat P$, and inside each block they only contribute to
the on-site energies $\varepsilon_m$. The analogy with the SSH model is restricted to this bipartite structure. 

\subsection{Chiral condition}\label{sec:chiral}

It is known that the parity operator plays a major role in
the SSH model; in particular, the fact that $\hat P$ anticommutes with $\hat H$ makes the energy spectrum symmetric.
This is the \textit{chiral} or \textit{sublattice} symmetry class (or particle-hole duality) of the SSH chain \cite{SSH1979}.

For this model, take the Hamiltonian of each excitation subsector and decompose it as $\hat H^{(n)} = \overline{\varepsilon}\mathbb{I} + \hat h^{(n)}$, where $\overline{\varepsilon}=\Tr \hat H^{(n)}/d$ is the mean on-site energy (it also depends on the excitation sector, but its superscript is dropped to lighten the notation),
and observe how the parity operator acts on $\hat h^{(n)}$. The $\overline\varepsilon$ term can be ignored since it is irrelevant to the dynamics within a block, where it only adds a global phase. Since $\hat P=\text{diag}(+1,-1,+1,...)$, it is easy to see that conjugation of $\hat h^{(n)}$ by $\hat P$ changes the off-diagonal elements as $\xi_m \to -\xi_m$ and leaves the diagonal elements $\varepsilon_m$ unchanged. Therefore, chiral symmetry is achieved in the TCM when the diagonal elements of $\hat h^{(n)}$ are zero. This
implies that $\varepsilon_0=\varepsilon_1=\dots=\varepsilon_m$. In principle, this would involve a lot of fine-tuning, but the on-site energy \eqref{eq:on_site_energy}
is a second-order polynomial in the chain position $m$, and for it to be constant it suffices that the coefficients of $m$ and $m^2$ vanish:

\begin{align}
    & \chi - 2(k-J) =0, \label{eq:flat1}\\
    & \Delta -2n\chi+2N(k-J)=0 \iff \Delta=\chi(2n-N). \label{eq:flat2}
\end{align}
The conditions in Eqs.~\eqref{eq:flat1}-\eqref{eq:flat2}, which are equivalent to a flat on-site energy, are referred to as the \textit{chiral condition}.
For $d\geq3$ these two conditions are also necessary, since a second-degree polynomial that takes the same value at three or more points is constant.
For $d=2$, instead, only $\varepsilon_0=\varepsilon_1$ is required, which is a single condition. 
Moreover, since $S$ only enters the constant term of $\varepsilon_m$, the same two conditions flatten every spin sector of the
$n$-th excitation block at once.

Then, if the chiral condition is satisfied, the diagonal contribution of $\hat H^{(n)}$ is entirely contained in $\overline{\varepsilon}\mathbb{I}$, and hence
\begin{equation}\label{eq:parity_anticommutation}
    \hat P \hat h^{(n)}  \hat P = -\hat h^{(n)}.
\end{equation}

The all-to-all character of the interactions $k$ and $J$ is essential here. Because they are uniform and all-to-all, they can be written in terms of $\hat S^2$ and $\hat S_z$ only, Eq.~\eqref{eq:collective_JK}, and contribute to $\varepsilon_m$ as a polynomial in $m$, which the chiral condition can flatten. Between nearest neighbors only, they would no longer depend only on $m$: the Ising term would give different energies to configurations with the same $m$ (it counts domain walls), and the dipole term would couple configurations within the same sublattice. Neither effect can be compensated by $\Delta$ and $\chi$, which only depend on $m$, so the chiral symmetry would then require $k=J=0$.

The chiral condition \eqref{eq:flat1}-\eqref{eq:flat2} contains some known results as particular cases. For a single emitter, $N=1$, the chain has $d=2$ sites,
there are no interactions between emitters, and the only condition is $\varepsilon_0=\varepsilon_1$, i.e.
\begin{equation}
    \Delta=\chi(2n-1),
\end{equation}
which is the resonance condition of the nonlinear JCM \cite{Zynda2026}, and reduces to $\Delta=0$ in the linear case \cite{Viotti_2021,Viotti_2024}.
For two emitters, $N=2$, the chiral condition reads $\chi=2(k-J)$ and $\Delta=2\chi(n-1)$, a line in parameter space that will be studied in detail in
Sec.~\ref{sec:N2}. For any $N$ in the single-excitation block, $n=1$, the symmetric chain again has $d=2$ sites, $\ket{D^N_0}\ket{1}$ and $\ket{D^N_1}\ket{0}$, and the condition $\varepsilon_0=\varepsilon_1$ is the hyperplane
\begin{equation}\label{eq:n1_locus}
    \Delta=\chi-2(N-1)(k-J),
\end{equation}
which does not require $\chi=2(k-J)$. In this case the doublet has eigenvalues $\varepsilon_\pm=\varepsilon_0\pm \xi_0=\varepsilon_0\pm g\sqrt N$, which display the collective enhancement of the coupling.
Finally, the point $\chi=\Delta=0$, $k=J$ is the only one that satisfies \eqref{eq:flat1}-\eqref{eq:flat2} for every $n$ simultaneously; any other choice
of parameters satisfying them selects one excitation block, since Eq.~\eqref{eq:flat2} depends on $n$.

\subsection{Chirality: doublets and zero modes}\label{sec:doublets}

The immediate consequence of the bare-energy degeneracy is that, upon
reordering the basis elements $\ket{\phi_m}$ into two sublattices
$A \oplus B$, the matrix $\hat h^{(n)}$ takes the block off-diagonal
form
\begin{equation}
    \hat h^{(n)} = \begin{pmatrix}
        0 & T \\
        T^\dagger & 0
    \end{pmatrix},
\end{equation}
where $T$ is a real matrix whose elements are determined by the
hopping amplitudes $\xi_m$. Consider a vector
$\psi_j = (u_j,v_j)$, with $u_j\in A$ and $v_j\in B$, satisfying
$T v_j = \Omega_j u_j$ and $T^T u_j = \Omega_j v_j$.
The action of $\hat h^{(n)}$ on this vector is then equivalent to
that of the Pauli operator $\hat\sigma_x$ in the two-dimensional
space spanned by $u_j$ and $v_j$. Consequently, its eigenvectors
are given by
 $\psi_j^\pm = \frac{u_j\pm v_j}{\sqrt{2}}$. 
It is easy to check that \begin{equation}
    \hat h \psi_j^\pm = \pm \Omega_j \psi_j^\pm.
\end{equation}

Note that $v_j$ ($u_j$) are the solutions to the eigenvalue problem $T^T T v_j = \Omega_j^2 v_j$ ($T T^ T u_j = \Omega_j^2 u_j$).
This proves that the eigenvectors $\psi_j^\pm$ come with paired eigenvalues $\pm \Omega_j$.  Although $T^T T$ is a simple matrix, its diagonalization
becomes very hard for many emitters. There is one
caveat involving the number of chain sites: if $d$ is odd, there also exists one unpaired state, which is a zero mode (zero energy). Since every site of
the smaller sublattice is coupled to the larger one, $T$ has rank $\min(\dim A,\dim B)$ and the zero mode lives entirely on the larger sublattice,
with no weight on the other one. 

In summary, the eigenvectors and eigenvalues satisfy

\begin{equation}
    \hat h^{(n)} \ket{E_j^\pm} = \pm \Omega_j \ket{E_j^\pm},
\end{equation}
where $\ket{E_j^\pm} = \frac{u_j\pm v_j}{\sqrt{2}}$, and to find the $\Omega_j$ one must solve $T^T T v_j = \Omega_j^2 v_j$. Also, the parity operator swaps
paired eigenvectors:

\begin{equation}
    \hat P \ket{E_j^\pm} = \ket{E_j^\mp}.
\end{equation}

These two equations, which express the pairing of eigenvalues and eigenvectors, are of central importance in what follows.

\subsection{Invariant family}

If the chiral condition holds, i.e. $\hat P \hat h^{(n)}  \hat P = -\hat h^{(n)}$, and the initial state satisfies
\begin{equation}\label{eq:initial_parity}
    \hat P \ket{\psi(0)}=\ket{\psi(0)}^*, 
\end{equation}
then the time-evolution operator $\hat U(t) = \exp(-i\hat H t)$ preserves this property, i.e.,

\begin{equation}\label{eq:parity_conservation}
    {\rm Eq.} \eqref{eq:parity_anticommutation} + {\rm Eq.} \eqref{eq:initial_parity} \implies \hat P \ket{\psi(t)}= \ket{\psi(t)}^*.
\end{equation}
To see this, note that $\hat h^{(n)}$ is a real matrix in the $\ket{\phi_m}$ basis, so that Eq.~\eqref{eq:parity_anticommutation} implies $\hat P e^{-i\hat h t}\hat P=e^{i\hat h t}=(e^{-i\hat h t})^*$. The mean energy only adds a global phase, $\hat U(t)=e^{-i\overline{\varepsilon}t}e^{-i\hat h t}$, so strictly speaking Eq.~\eqref{eq:parity_conservation} holds for the representative $\ket{\psi(t)}=e^{-i\hat h t}\ket{\psi(0)}$, and for the physical ket up to a global phase. Since only rays are relevant, this representative is used throughout.

In terms of the complex amplitudes of the state in the $\ket{\phi_m}$ basis, Eq. \eqref{eq:parity_conservation} reads 
\begin{equation} \label{eq:coef_constraints}
    \begin{cases}
    c_m = c_m^* \implies c_m\in \mathbb{R}  \quad  \text{for $m$ even}, \\
    c_m = -c_m^* \implies c_m\in i\mathbb{R} \quad \text{for $m$ odd}.
\end{cases}
\end{equation}

That is, the amplitudes are real on sublattice A and imaginary on sublattice B.
The set of such states is denoted by $\mathcal{P}$:
\begin{equation}\label{eq:Pcal}
    \mathcal{P}=\left\{[\psi]\in\mathbb{CP}^{d-1}:\ \hat P\ket{\psi}=\ket{\psi^{*}}\right\}
\;\cong\;\mathbb{RP}^{d-1},
\end{equation}
which is a real form of $\mathbb{CP}^{d-1}$: it has real dimension $d-1$, half that of the projective space. For a ray, the condition is understood as the existence of a representative that satisfies it, or equivalently $\hat P\ket{\psi}=e^{i\beta}\ket{\psi^*}$ for some phase $\beta$.

It is useful to see what $\mathcal{P}$ looks like in the eigenbasis of $\hat h^{(n)}$. Writing $\ket{\psi}=\sum_j(c_j^+\ket{E_j^+}+c_j^-\ket{E_j^-})+c_Z\ket{Z}$, with $\ket{Z}$ the zero mode when $d$ is odd, and using that the eigenvectors are real and $\hat P\ket{E_j^\pm}=\ket{E_j^\mp}$, the condition $\hat P\ket{\psi}=\ket{\psi^*}$
becomes
\begin{equation}\label{eq:Pcal_eigenbasis}
    c_j^-=\left(c_j^+\right)^*,\qquad c_Z\in\mathbb{R}\ (\text{or } i\mathbb{R} \text{ if } \ket{Z}\in B).
\end{equation}
Two consequences follow. First, on $\mathcal{P}$ the two members of every doublet are always equally populated, $|c_j^+|=|c_j^-|$. Second, restricted to a single doublet, $\mathcal{P}$ is the set of states $e^{i\alpha}\ket{E_j^+}+e^{-i\alpha}\ket{E_j^-}$ with arbitrary relative phase, i.e. the whole equator of the Bloch sphere of that doublet, and not a single balanced state. 

This family of states is important because it is a real space that is invariant under the dynamics: the time evolution cannot take a state out of $\mathcal{P}$. Moreover, as shown in the next section, the geometric phase is binary on this set.

\section{Geometric phase in the closed system}\label{sec:gp_closed}

The analogy with the SSH chain made it possible to use known results and symmetries. These results are now used to show that, under specific circumstances, the geometric phase can only take the values 0 or $\pi$.

This work employs the kinematic formulation of the geometric phase \cite{Pancha1956,Mukunda1993a,Mukunda1993b,Bhandari1988}, which applies to noncyclic
evolutions. For a pure state evolving unitarily, the geometric phase associated with the path traced in projective Hilbert space at time $t$ is
\begin{equation}\label{eq:phi_u}
    \phi_u(t)=\arg \braket{\psi(0)}{\psi(t)} - \Im \int_{0}^tdt' \big\langle\psi(t')\big|\dot \psi(t')\big\rangle.
\end{equation}
The argument of the overlap between the initial and final states is the Pancharatnam (total) phase, and the integral is the dynamical contribution. Subtracting the latter leaves only the geometric part of the phase. This expression is invariant under gauge transformations $\ket{\psi(t)}\to e^{i\alpha(t)}\ket{\psi(t)}$, it only depends on the path of the ray, and it is well defined
as long as $\braket{\psi(0)}{\psi(t)}\neq0$. 

Both terms of Eq.~\eqref{eq:phi_u} simplify on $\mathcal P$. Since the amplitudes of a state in $\mathcal P$ are real on sublattice A and imaginary on B, a fixed change of phase on B turns it into a real vector. This is done by the unitary operator $\hat Q=\hat\Pi_A-i\hat\Pi_B$, where $\hat\Pi_A$ ($\hat\Pi_B$) is the projector onto sublattice A (B): for any $|\psi\rangle\in\mathcal P$, $|r\rangle\equiv\hat Q|\psi\rangle$ has real components. Since $\hat Q$ does not depend on time and  $|\psi(t)\rangle=e^{-i\hat ht}|\psi(0)\rangle$ remains in $\mathcal P$ by Eq.~\eqref{eq:parity_conservation}, $|r(t)\rangle$ is real at all times and the Berry connection is
\begin{equation}
\langle\psi(t)|\dot\psi(t)\rangle=\langle r(t)|\dot r(t)\rangle =\frac{1}{2}\,\frac{d}{dt}\langle r(t)|r(t)\rangle=0,
\end{equation}
where the second equality uses that $|r(t)\rangle$ is real. The dynamical term in Eq.~\eqref{eq:phi_u} therefore vanishes; equivalently, $\langle\hat h\rangle=i\langle\psi|\dot\psi\rangle=0$ on $\mathcal P$. For the same reason the overlap $z(t)=\langle\psi(0)|\psi(t)\rangle=\langle r(0)|r(t)\rangle$ is real, and
\begin{equation}
\label{eq:gp_quantized}
\phi_u(t)=\arg z(t)=
\begin{cases}0 & \text{if } z(t)>0,\\ \pi & \text{if } z(t)<0.\end{cases}
\end{equation}
The phase can therefore only change, by exactly $\pi$, when $z(t)$ crosses zero, i.e. when the state goes through a state orthogonal to the initial one, where the Pancharatnam phase is undefined.

Note that Eq.~\eqref{eq:gp_quantized} does not say that the phase is constant: which of the two values it takes depends on the trajectory, through the number of times $z(t)$ has crossed zero. What it says is that the phase cannot take any other value, and  therefore cannot drift continuously. In this sense the GP is binary on $\mathcal{P}$, but it is not an invariant, since it jumps by $\pi$ each time $z(t)$ crosses zero, but the symmetry restricts it to $\{0,\pi\}$ for any parameters satisfying the chiral condition, at any time,
and for any initial state in $\mathcal{P}$.

For two sites ($d = 2$), $\hat h = \xi_0\hat\sigma_x$ and its eigenstates are $\ket{E^\pm} = (\ket{\phi_0}\pm\ket{\phi_1})/\sqrt2$, with energies $\pm \xi_0$. On the Bloch sphere of the doublet, with $\ket{E^\pm}$ at the poles, Eq.~\eqref{eq:Pcal_eigenbasis} says that $\mathcal P$ is the equator, and in terms of the basis $\ket{\phi_m}$, Eq.~\eqref{eq:coef_constraints} says that its states have coordinates $(\cos\alpha, -i\sin\alpha)$. Take $|\psi(0)\rangle = (|E^+\rangle + e^{i\varphi}|E^-\rangle)/\sqrt{2} = e^{i\varphi/2}\left[\cos(\varphi/2)|\phi_0\rangle - i\sin(\varphi/2)|\phi_1\rangle\right] \in \mathcal{P}$, i.e.\ $\alpha=\varphi/2$.
Then
\begin{equation}
  \ket{\psi(t)} = \frac{e^{-i \xi_0 t}\ket{E^+}+e^{i(\xi_0 t+\varphi)}\ket{E^-}}{\sqrt2},
\end{equation}
with $ z(t)= \braket{\psi(0)}{\psi(t)}=\cos(\xi_0 t)$, the same for every initial state in $\mathcal P$. The state moves along the equator with angular velocity $2 \xi_0$. For $\xi_0 t<\pi/2$, $z>0$ and $\phi_u=0$. At $\xi_0 t = \pi/2$ the state reaches $(|E^+\rangle - e^{i\varphi}|E^-\rangle)/\sqrt{2}$, the opposite point of the equator, which is orthogonal to the initial state (for $\varphi = 0$ this is $|\phi_1\rangle$), and $\phi_u$ jumps to $\pi$. At $\xi_0 t=\pi$ the equator has been traversed once and $z=-1$: the curve encloses a hemisphere, of solid angle $2\pi$, and $\phi_u=\pi$ is Berry's half solid angle. In this case the two readings of the phase, the sign of a real overlap and the enclosed area, coincide. The phase then jumps by $\pi$ at every zero of $z$, $\xi_0 t=\pi/2+k\pi$, at the same times for all states of $\mathcal P$.

For $N=1$ the chiral condition is the resonance condition, and the initial state $\ket{e,0}$ used in Refs.~\cite{Viotti_2021,Zynda2026} belongs to $\mathcal P$. In the notation of the example, $\ket{g,1}=\ket{\phi_0}$ and $\ket{e,0}=\ket{\phi_1}$, i.e.\ $\varphi=\pi$. A superposition $\cos(\theta/2)\ket{e,0}+e^{i\varphi_0}\sin(\theta/2)\ket{g,1}$ belongs to $\mathcal P$ only for $\varphi_0=\pm\pi/2$ (or $\theta=0,\pi$). This explains the steps of the GP found on resonance in Ref.~\cite{Viotti_2021}: the GP stays at $0$ or $\pi$ and jumps by $\pi$ each time the state passes through the state orthogonal to the initial one, which for $\ket{e,0}$ is $\ket{g,1}$. For $d=2$ every curve in $\mathcal P$ lies on a great circle, which is a geodesic, and the result is that of Mukunda and Simon~\cite{Mukunda1993b}.

For $d \geq 3$ this is no longer true. For example, take $N=2$ and the real state with populations $(1/6, 2/3, 1/6)$ on $(\ket{E^-}, \ket{Z}, \ket{E^+})$, where $\ket{E^\pm}$ have energies $\pm\Omega$ and $\ket{Z}$ has zero energy. Its overlap is $z(t) = 2/3 + (1/3)\cos\Omega t$: it returns to the initial state without going through an orthogonal one, so its trajectory is not a geodesic. Its phase is nevertheless zero. What fixes the phase is not the shape of the curve but the fact that all overlaps between states of $\mathcal{P}$ are real, therefore the phase can only take the values $0$ or $\pi$, and it changes only where the overlap with the initial state vanishes. For a closed curve this means that the enclosed area is a multiple of $2\pi$, as in the $d=2$ example, where the equator encloses a hemisphere and gives $\pi$. In geometric terms, $\mathcal{P}$ is a Lagrangian submanifold of $\mathbb{CP}^{d-1}$, and curves inside it have geometric
phase $0$ or $\pi$. This goes beyond the result of Mukunda and Simon~\cite{Mukunda1993a}, which
relies on geodesics. Later work defined null phase curves (NPCs)~\cite{Rabei1999} and null phase manifolds~\cite{Chaturvedi2013}, i.e., curves (manifolds) with vanishing geometric phase, which require the
Bargmann invariants along the curve to be real and positive. In this sense, they are more general than geodesic curves, since a geodesic arc is an NPC as long as it does not reach an orthogonal state, but the converse is not true. In this work, the Bargmann invariants on $\mathcal{P}$ are real but can be negative, which is why the phase takes the values $0$ or $\pi$ instead of only $0$.

The use of chain or lattice analogies in quantum optics is an established methodology \cite{saugmann2023fock}, but, to our knowledge, it has not been applied to explain properties of the geometric phase in quantum-optical systems.

\section{Open system: non-Hermitian dynamics and GP}\label{sec:open_system}

This section extends the model to include interactions with an environment. The goal is to show that there exist situations in which the geometric phase is protected against dissipation. The key is the symmetry discussed above, which the dissipation channels do not break, therefore the parity of Eq.~\eqref{eq:parity_conservation} is preserved, and the GP remains binary.

\subsection{Master equation and geometric phase}\label{sec:lindblad}

To incorporate environmental effects, consider the interaction with a $T=0$ reservoir. In this case, the system dynamics is described by a Lindblad master equation of the form
\begin{equation}
    \hat{\dot{\rho}}(t)=-i[\hat{H},\hat{\rho}]+\gamma \mathcal{D}(\hat{a})+p \sum_{i=1}^{N} \mathcal{D}(\hat{\sigma}_-^{(i)}),
    \label{eq:lindblad}
\end{equation}
where $\mathcal{D}(\hat{O}) = \frac{1}{2}\left(2\hat{O}\hat{\rho}\hat{O}^\dagger - \{\hat{O}^\dagger \hat{O}, \hat{\rho}\}\right)$
denotes the standard Lindblad dissipator. This description is valid under the Born, Markov and secular approximations, i.e., for weak system-environment coupling.
In the present case, the first dissipator describes cavity decay at rate $\gamma$, while the second describes the spontaneous emission of the emitters at rate $p$.

Pure dephasing and thermal excitation are not included; they are
briefly discussed in Sec.~\ref{sec:scope}, where the reason for this
choice becomes clear.

The geometric phase can also be generalized to open-system dynamics.
For a mixed state $\rho(t)=\sum_k \omega_k(t)\ket{\psi_k(t)}\bra{\psi_k(t)}$, the kinematic approach gives \cite{Tong2004}
\begin{equation}\label{eq:phi_g_tong}
    \begin{aligned}
    \phi_g(t)=\arg \Big( & \sum_{k} \sqrt{\omega_k(0)\omega_k(t)} \braket{\psi_k(0)}{\psi_k(t)} \\
     & \times  e^{-\int_{0}^{t}dt'\braket{\psi_k(t')}{\dot\psi_k(t')}} \Big),
    \end{aligned}
\end{equation}
which has been widely used to study open systems \cite{LV2006,LV2010,TLSLV2010,LV2013,LV2015}. For an initially pure state only one eigenvalue is
nonzero at $t=0$, and Eq.~\eqref{eq:phi_g_tong} reduces to Eq.~\eqref{eq:phi_u}, with the time-evolved ket $\ket{\psi(t)}$ replaced by the eigenvector $\ket{\psi_+(t)}$ of the density matrix whose eigenvalue is initially one, i.e. $\hat{\rho}(0)=\ket{\psi_+(0)}\bra{\psi_+(0)}$. The vector $\ket{\psi_+(t)}$ is said to be the GP-carrying eigenvector.

The effect of the environment on the geometric phase is then quantified by
\begin{equation}\label{eq:delta_phi}
    \delta\phi(t)=\phi_g(t)-\phi_u(t),
\end{equation}
the difference between the open and closed (unitary) evolutions of the same initial state. This is the usual measure of how much the environment modifies the unitary geometric phase. If $\delta\phi$ remains negligible, the GP is usually said to be robust \cite{Viotti_2024}.

\subsection{Non-Hermitian Hamiltonian for the initial block}\label{sec:trajectories_method}

Equation~\eqref{eq:phi_g_tong} does not require the full $\hat\rho(t)$, only its
eigenvector $\ket{\psi_+(t)}$. For a $T=0$ environment, this eigenvector can be
obtained exactly within the quantum-trajectory picture. This is why the choice of a zero-temperature environment is not merely a simplification.

The master equation can be regrouped into a non-Hermitian part and a jump part,
\begin{equation}\label{eq:lindblad2}
    \dot{\hat\rho}(t)=-i\left(\hat H_{\text{eff}}\hat\rho-\hat\rho\hat H_{\text{eff}}^\dagger\right)
    +\sum_{j=0}^{N}\hat L_j\hat\rho\hat L_j^\dagger,
\end{equation}
with jump operators $\hat L_0=\sqrt\gamma\,\hat a$ and $\hat L_k=\sqrt p\,\hat\sigma_-^{(k)}$,
$k=1,\dots,N$, and effective Hamiltonian
\begin{eqnarray}\label{eq:Heff}
    \hat H_{\text{eff}} &=&\hat H-\frac{i}{2}\sum_{j=0}^{N}\hat L_j^\dagger\hat L_j
    \equiv \hat H-i\hat\Gamma
    \nonumber \\ &=&\hat H-i\frac{\gamma}{2}\hat a^\dagger\hat a-i\frac{p}{2}\sum_{k=1}^{N}\hat\sigma_+^{(k)}\hat\sigma_-^{(k)} .
\end{eqnarray}
This is an exact rewriting of the Lindblad equation; no approximation is involved.

For the geometric phase, however, only the initial block is required (see Appendix~\ref{app:nonHermitian} for details). For $n=n_0$ (the initial state excitation number) the
jump term vanishes and
\begin{equation}\label{eq:initial_block}
     \dot {\hat\rho}_{n_0}=-i\left(\hat H^{(n_0)}_{\text{eff}}\hat \rho_{n_0}
        -\hat \rho_{n_0}\hat H^{(n_0)\dagger}_{\text{eff}}\right).
\end{equation}
For a pure initial state $\hat\rho(0)=\ket{\psi_0}\bra{\psi_0}$ with $\ket{\psi_0}$ in the
$n_0$-excitation block, the solution is
\begin{equation}\label{eq:rank1}
    \hat \rho_{n_0}(t)=\ket{\tilde\psi(t)}\bra{\tilde\psi(t)},\qquad
    \ket{\tilde\psi(t)}=e^{-i\hat H^{(n_0)}_{\text{eff}}t}\ket{\psi_0},
\end{equation}
where $\|\tilde\psi(t)\|^2$ is the probability that no jump has occurred up to time $t$.
The projection of $\hat\rho(t)$ onto the initial block thus coincides exactly with the
unnormalized no-jump trajectory: the only history compatible with remaining in that block
is the one in which no excitation has been lost. Since $\hat\rho(t)$ is block-diagonal and
its restriction to the initial block has rank one,
$\ket{\tilde\psi(t)}/\|\tilde\psi(t)\|$ is an eigenvector of $\hat\rho(t)$ with eigenvalue
$\|\tilde\psi(t)\|^2$, and it is the continuation of the eigenvector with
eigenvalue one at $t=0$,
\begin{equation}\label{eq:pointer}
    \ket{\psi_+(t)}=\frac{\ket{\tilde\psi(t)}}{\|\tilde\psi(t)\|},
\end{equation}
unambiguously so even when its eigenvalue crosses those of the
lower blocks. As this is the only eigenvector contributing to the geometric phase
(Eq.~\eqref{eq:phi_g_tong}), the lower blocks are not needed.
The GP of the open system is thus the GP of a pure state evolving
with $\hat H_{\rm eff}$, and its protection reduces to a symmetry
of $\hat H_{\rm eff}$, discussed next.

\subsection{Protection of the GP via chiral symmetry}\label{sec:gp_protection}

To find a mechanism that protects the GP, the appropriate perspective is to identify what made it quantized in the first place. Equation \eqref{eq:parity_conservation}
is the key: it says that under the chiral condition there is an invariant set of states which the dynamics cannot leave and, moreover, on this set the GP is
forced to be either $0$ or $\pi$. If this mechanism is preserved under dissipation, i.e., if the set $\mathcal{P}$ is still invariant, then the GP
remains binary. The key point is then to reproduce Eq.~\eqref{eq:parity_conservation} for the non-Hermitian Hamiltonian describing the
evolution of the initial excitation block.

To do this, first note that the dissipator $\hat \Gamma$ is diagonal in the $\ket{\phi_m}$ basis and counts the excitations:
\begin{equation}\label{eq:Gamma_m}
    \begin{aligned}
    \hat \Gamma \ket{\phi_m} & = \left(\frac{\gamma}{2} N_{ph} + \frac{p}{2} N_{at}\right)\ket{\phi_m} \\
    & = \frac{1}{2}\left[\gamma (n-m) + p\,m\right]\ket{\phi_m} \\
    & = \frac{1}{2}\left[\gamma n - m\,\delta\right]\ket{\phi_m}, \qquad \delta\equiv\gamma-p.
    \end{aligned}
\end{equation}
The environment adds an imaginary part to the site energies. Its constant part only produces a global decay of the norm, so
all the nontrivial effects of dissipation are controlled by the single parameter $\delta=\gamma-p$. In particular, for $\gamma=p$ the dissipator is
proportional to the identity in every block and the ray evolves exactly as in the closed system, for any parameters. The interesting case is therefore $\gamma\neq p$.
Since $\hat\Gamma$ is diagonal, it immediately follows that it commutes with $\hat P$, and therefore
\begin{equation}
    \hat P \hat \Gamma \hat P = \hat \Gamma.
\end{equation}
Taking the non-Hermitian Hamiltonian of the initial excitation sector, $\hat H_{\text{eff}}=\overline{\varepsilon}\mathbb{I}+\hat h - i\hat \Gamma$ (dropping the superscript $n_0$ to lighten the notation),
and leaving the mean energy aside, which again only contributes a global phase, one has
\begin{equation}\label{eq:nhH_parity}
    \hat P (\hat h - i\hat\Gamma) \hat P = -\hat h - i \hat \Gamma = -(\hat h - i\hat\Gamma)^*.
\end{equation}
Note that this relation only requires the chiral condition \eqref{eq:flat1}-\eqref{eq:flat2}, and holds for arbitrary $\gamma$ and $p$. 

However, the sublattice (particle-hole for Hermitian systems) form $\hat P\hat H_{\text{eff}}\hat P=-\hat H_{\text{eff}}$ is lost. What survives is $\hat P\hat H_{\text{eff}}^\dagger\hat P=-\hat H_{\text{eff}}$, which in the non-Hermitian classification \cite{Kawabata2019,Bernard2001} is precisely chiral symmetry. 

To see the consequence on the spectrum consider that, if
$(\hat h-i\hat\Gamma)\ket{v}=\mu\ket{v}$, then Eq.~\eqref{eq:nhH_parity} gives $(\hat h-i\hat\Gamma)\hat P\ket{v^*}=-\mu^*\hat P\ket{v^*}$, so the
eigenvalues come in pairs $(\mu,-\mu^*)$. The two members of each dissipative doublet have opposite energies and \textit{equal} decay rates, while an
unpaired eigenvalue, such as the one of the zero mode, is purely imaginary. 

Since the non-Hermitian dynamics of this block is exact, the evolution operator is simply $U(t)=\exp(-i \hat H_{\text{eff}} t)$, and therefore Eq.~\eqref{eq:nhH_parity} implies that
\begin{equation}
    \hat P \hat U(t) \hat P = \hat U(t)^*,
\end{equation}
again up to the global phase $e^{-2i\overline{\varepsilon}t}$.

Following the same procedure as before, if the initial state satisfies Eq.~\eqref{eq:initial_parity}, then the set $\mathcal{P}$ is also invariant in the
dissipative case, i.e. Eq.~\eqref{eq:parity_conservation} holds for $\ket{\tilde\psi(t)}$. Since the normalization in Eq.~\eqref{eq:pointer} is a
real positive factor, it also holds for the state $\ket{\psi_+(t)}$, which therefore remains in $\mathcal{P}$ at all times. The argument of
Sec.~\ref{sec:gp_closed} applies without change to $\ket{\psi_+(t)}$, so both $\phi_g$ and $\phi_u$ are $\mathbb{Z}_2$-valued.

Let $\ket{\psi_u(t)}=e^{-i\hat ht}\ket{\psi_0}$ be the closed evolution, and let $z_u(t)=\braket{\psi_0}{\psi_u(t)}$ and $z_g(t)=\braket{\psi_0}{\psi_+(t)}$ be the overlaps of the closed and open evolutions with the initial state. Both are real, so each phase changes, by $\pi$, only where its own overlap changes sign. Hence $\delta\phi=0$ whenever $z_u$ and $z_g$ have the same sign, and $\delta\phi=\pm\pi$ when they have opposite signs. The environment cannot change the values of the GP, only when it jumps. As long as the open path stays close to the closed one, each zero of $z_u$ has a nearby zero of $z_g$, and the two phases differ only in the short windows between them. This is the sense in which the GP is robust here: $\delta\phi$ is not merely small, it is exactly zero outside these windows. Their width is computed for $d=2$ in Sec.~\ref{sec:deviations} and evaluated numerically in Sec.~\ref{sec:numerics}; states for which the zeros do not stay paired are discussed at the end of Sec.~\ref{sec:deviations}.

\subsection{Deviations from unitarity}\label{sec:deviations}

Section~\ref{sec:gp_protection} shows that the environment cannot take the state out of $\mathcal P$, and therefore cannot change the values of the GP. It can still change how the state moves inside $\mathcal P$, in particular, it can deform the path and change the speed along it. Both changes can shift the times at which the overlap crosses zero, and therefore the windows mentioned earlier. 

\begin{figure*}[t]
    \centering  \includegraphics[width=0.92\linewidth]{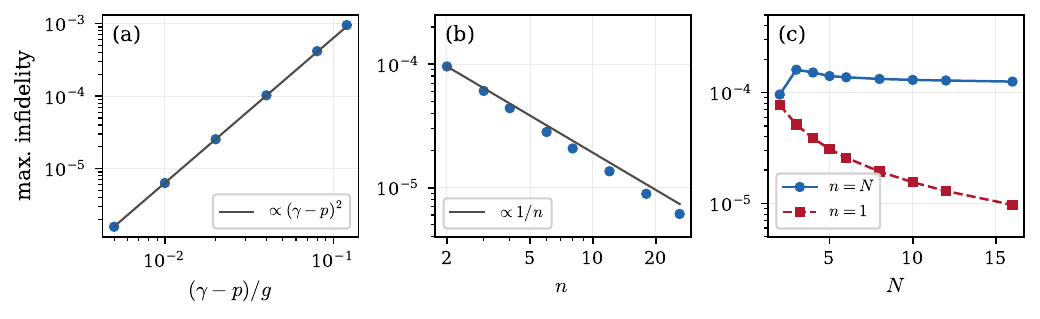}
    \caption{Maximum ray infidelity between the open and closed evolutions over six Rabi periods,
    under the chiral condition, for the balanced state $\ket{u_1}\in\mathcal{P}$. (a) As a
    function of $\gamma-p$, for $N=3$, $n=3$. (b) As a function of $n$, for $N=2$. (c) As a
    function of $N$, for $n=N$ and $n=1$.}
    \label{fig:residual}
\end{figure*}

\begin{figure*}[t]
    \centering  \includegraphics[width=0.86\linewidth]{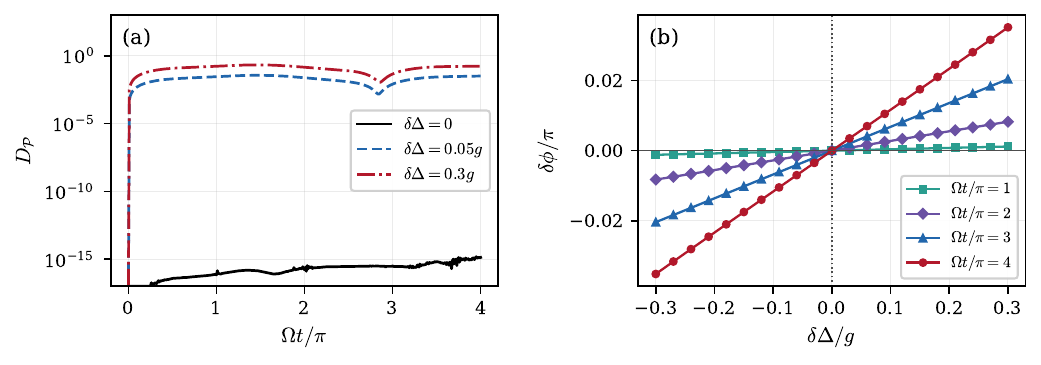}
    \caption{Full Lindblad simulation for $N=3$, $n=3$, with the same initial state $\ket{u_1}\in\mathcal P$ for all detunings. (a) Distance $D_{\mathcal P}$     from the protected family, Eq.~\eqref{eq:distP}, of the GP-carrying state $\ket{\psi_+(t)}$, under the chiral condition and for two detunings $\delta\Delta$ away from it. (b) $\delta\phi$ as a function of $\delta\Delta$, sampled at four
    different times.}
    \label{fig:quantization}
\end{figure*}

For $d=2$ ($N=1$, or $n=1$ for any $N$) only the speed changes, and the shift of the
crossings can be computed analytically. Under the chiral condition the Hamiltonian is $\hat h=\xi_0\hat\sigma_x$ and $\hat\Gamma=\overline{\Gamma}+b\,\hat\sigma_z$, with $b=\delta/4$. The protected set $\mathcal{P}$ is the great circle of states $(\cos\alpha,\,-i\sin\alpha)$. Inserting this form into the non-Hermitian Schr\"odinger equation shows that the normalized state stays on the circle, and that its angle obeys (Appendix~\ref{app:two_site})
\begin{equation}\label{eq:d2_flow}
    \dot\alpha=\xi_0+b\sin2\alpha .
\end{equation}
Without dissipation ($b=0$) the angle rotates uniformly, $\alpha=\xi_0 t$. With dissipation the state moves along exactly the same path, but at a non-uniform speed. The environment changes when each point of the path is reached, not which points are visited.

This non-uniform speed has two consequences, of different order in $\delta$. Take, as in Sec.~\ref{sec:gp_closed}, $\ket{\psi(0)}=\ket{\phi_0}$, i.e.\ $\alpha(0)=0$. The overlap with the initial state is $z(t)=\cos\alpha(t)$, so the phase jumps to $\pi$ when $\alpha$ reaches $\pi/2$. The time needed to go from $\alpha=0$ to a given $\alpha$ is $\int_0^\alpha d\alpha'/(\xi_0+b\sin2\alpha')$. To first order in $b$ the integrand is
\begin{equation}
    \frac{1}{\xi_0+b\sin2\alpha}\simeq\frac{1}{\xi_0}-\frac{b}{\xi_0^2}\sin2\alpha .
\end{equation}
First, the zero crossing of $z$ is displaced at first order. Integrating up to $\alpha=\pi/2$, and using $\int_0^{\pi/2}\sin2\alpha\,d\alpha=1$, the open evolution reaches the crossing at
\begin{equation}
    t_d\simeq\frac{\pi}{2 \xi_0}-\frac{b}{\xi_0^2},
\end{equation}
instead of at $t_u=\pi/2 \xi_0$. Second, the period changes only at second order. Over a full period, from $\alpha=0$ to $\pi$, the first-order term integrates to zero, and the exact result is
\begin{equation}
    T=\frac{\pi}{\sqrt{\xi_0^2-b^2}}\simeq\frac{\pi}{\xi_0}\Big(1+\frac{b^2}{2 \xi_0^2}\Big).
\end{equation}

Physically, for $b>0$ the state moves faster than $\xi_0$ during the first half of each period and slower during the second half. The two effects compensate over a period, but not at the crossing. The first crossing is reached after a quarter of a turn, and what matters is which quarter. Starting from $\ket{\phi_0}$ ($\alpha=0$), the whole quarter lies in the fast half, and the crossing is advanced by $ b/\xi_0^2 $. For a general state of Sec.~\ref{sec:gp_closed}, $\alpha(0) =\varphi/2$, the integral runs from $\varphi/2$ to $\varphi/2 + \pi/2$ and gives a first-order shift $-(b/\xi_0^2) \cos(\varphi)$. For $\varphi=\pi/2$ the quarter is half fast and half slow, and the crossing moves only at second order. Between $t_d$ and $t_u$ the open and closed overlaps have opposite signs, so $\delta\phi=\pi$ during a time $|b \cos \varphi|/\xi_0^2$ around each crossing. The frequency shift only makes this window drift slowly, by $\pi b^2/2 \xi_0^3$ per crossing. Both effects vanish for $\gamma=p$, and $T$ diverges at
the exceptional point $|b|=\xi_0$.

For $d\geq3$ the environment also changes the path, and the ray $\ket{\psi_+(t)}$ deviates from the unitary one $\ket{\psi_u(t)}$. 

The reason is that the eigenvectors of $\hat h-i\hat\Gamma$ are tilted with respect to those of $\hat h$, because $\hat \Gamma$ couples different eigenstates of $\hat h$. Although $\hat\Gamma$ is diagonal in the $\ket{\phi_m}$ basis, it takes a different value on each site, Eq.~\eqref{eq:Gamma_m}, and the eigenstates of $\hat h$ are superpositions of several sites.  The tilt angle is of order $\delta/\Delta E$, where $\Delta E$ is the spacing between the eigenvalues of $\hat h$. A state prepared as a superposition of eigenstates of $\hat h$ thus acquires small components along other directions of $\mathcal{P}$ (for $N=2$, mainly along the zero mode, see Sec.~\ref{sec:N2} and Fig.~\ref{fig:ray}). For the balanced state of the highest doublet, $\ket{u_1}=(\ket{E_1^+}+\ket{E_1^-})/\sqrt2$, whose closed evolution only involves this doublet, $z_u(t)=\cos\Omega t$, with Rabi period $T_R=\pi/\Omega$, Fig.~\ref{fig:residual} shows the maximum of the resulting ray infidelity, $\max_t\left(1-|\braket{\psi_u(t)}{\psi_+(t)}|^2\right)$, along the whole evolution. It is of order $10^{-4}$ for the parameters used here. Figure~\ref{fig:residual} shows that \hyperref[fig:residual]{(a)} it is quadratic in $\delta$, \hyperref[fig:residual]{(b)} decreases as $1/n$, as expected from a tilt of order $\delta/\Omega$ with $\Omega\propto\sqrt n$ (see Sec.~\ref{sec:N2}), and \hyperref[fig:residual]{(c)} remains bounded as $N$ grows. The ray infidelity is dominated by the tilt of the eigenvectors, and the frequency shift contributes only marginally when both effects coexist (for $n=1$, where $d=2$, only the second one is present).

A generic state of $\mathcal{P}$ has weight on several doublets, and different doublets decay at different rates. Their relative weights then drift slowly in time, and the ray deviation is larger (up to a few percent for $N\sim10$ and $\gamma t\leq1$). This drift also happens inside $\mathcal{P}$, so the phase remains binary, but the drift can change the number of zeros of $z_g$. For a state of $\mathcal P$ involving multiple doublets and a zero mode, Eq.~\eqref{eq:Pcal_eigenbasis} gives $z_u(t)=w_Z+\sum_j w_j\cos\Omega_jt$, where $w_j=2|c_j^+|^2$ is the weight of the $j$-th doublet and $w_Z=|c_Z|^2$ that of the zero mode, and in the open evolution each weight decays at its own rate. Within a single doublet the weights cannot drift, because both members decay at the same rate, and each zero of $z_g$ stays close to a zero of $z_u$. With weight on more than one mode, two zeros of $z_g$ can instead merge and disappear as the weights change. For instance, the zero mode decays more slowly than the doublets, and a state with weight on both eventually stops crossing zero, while $z_u$ keeps doing so. From then on, $|\delta\phi|=\pi$ during a finite part of each period, not only in short windows. In general, however, this takes a long time, and by then the eigenvalue of the GP-carrying eigenvector, i.e.\ the no-jump probability, is already very small, unless the initial weight of the zero mode is close to that of the doublets.

\subsection{Numerical verification}\label{sec:numerics}

The results of Secs.~\ref{sec:trajectories_method}-\ref{sec:deviations} were derived for arbitrary $N$ and $n$, but they rely on two steps that are worth checking independently: the reduction of the master equation to the no-jump evolution, and the invariance of $\mathcal P$ under $\hat H_{\rm eff}$. To test both, the full Lindblad equation was solved numerically, without using the reduction, and the GP-carrying state $\ket{\psi_+(t)}$ was obtained by diagonalizing $\hat\rho(t)$. This was done for blocks larger than the two-emitter case of Sec.~\ref{sec:N2}, both under the chiral condition and away from it. Truncating the cavity at $n_0$ photons is exact, because the dynamics never leaves the blocks with $n\leq n_0$. Unless stated otherwise, $\gamma=0.1g$, $p=0.05g$, $k=0.25g$ and $J=0.15g$, with $\chi$ and $\Delta$ set by the chiral condition. The state $\ket{\psi_+(t)}$, obtained by diagonalizing $\hat\rho(t)$, coincides with the normalized no-jump ket \eqref{eq:pointer} to machine precision.

First, the protection of the GP relies on the GP-carrying state never leaving $\mathcal P$. A natural measure to monitor if the state leaves $\mathcal{P}$ is the fidelity-type distance between the two sides of the defining condition, Eq.~\eqref{eq:initial_parity},
\begin{equation}\label{eq:distP}
    D_{\mathcal P}(\psi)=\sqrt{1-\left|\bra{\psi^*}\hat P\ket{\psi}\right|},
\end{equation}
where $\ket{\psi^*}$ is the complex conjugate of $\ket{\psi}$ in the chain basis. It vanishes if and only if $[\psi]\in\mathcal P$ and, unlike $z$, does not involve the initial state, so it remains well defined where $z$ vanishes.
Figure~\hyperref[fig:quantization]{\ref{fig:quantization}(a)} shows $D_{\mathcal P}$ for the GP-carrying state, for $N=3$, $n=3$.
Under the chiral condition it stays at the level of round-off errors during the whole evolution, this means that the state never leaves $\mathcal{P}$. Away from it, $D_\mathcal{P}$ quickly becomes nonzero and the state leaves $\mathcal{P}$. 

Panel (b) shows the effect on the phase. Sampled at times $\Omega t/\pi = 1,\dots,4$, with $\Omega$ the frequency of the highest doublet involved, the difference $\delta\phi$ vanishes under the chiral condition and grows linearly with the detuning away from it. This is the case for all sampled times, which shows that this is not a transient property. Moreover, since the error accumulates over each period, it is clear that the slope is higher for longer sample times.

The same holds for other pairs $(N,n)$ and other tuning parameters, such as the nonlinearity $\chi$ (explicitly checked for the pairs $(N,n)=(2,2),(3,1),(4,2)$ and breaking the chiral condition either with detuning or with $\chi$). However, $\delta\phi$ is much more sensitive to the detuning condition, Eq.~\eqref{eq:flat2}, than to Eq.~\eqref{eq:flat1}. Varying the parameters along $D_\Delta=\Delta-\chi(2n-N)$ (with $\chi$, $k$ and $J$ fixed) and along $D_\chi=\chi-2(k-J)$ (with $\Delta$ and $\chi$ fixed), which measure the distance to each condition, Eqs.~\eqref{eq:flat1}--\eqref{eq:flat2}, the sensitivity to each parameter can be estimated. Numerically, for $N=2$, $n=2$, after six Rabi periods, $|\partial\delta\phi/\partial D_\Delta|\simeq 10 \times |\partial\delta\phi/\partial D_\chi|$. Condition~\eqref{eq:flat2} must therefore be set about ten times more precisely than condition~\eqref{eq:flat1}. This compares the two conditions, not the two parameters: changing $\chi$ alone, at fixed $\Delta$, $k$ and $J$, breaks both conditions at once.

\section{Example: Two-emitter Tavis-Cummings}\label{sec:N2}

This section works out the smallest case in which the chain has more than two sites, $N=2$ emitters.  For two emitters the total spin within each excitation sector is either $S=1$ or $S=0$. The singlet $|\psi^-\rangle=(|eg\rangle-|ge\rangle)/\sqrt{2}$ is not coupled to the cavity and is left aside. For $n\ge 2$ the triplet block is a chain of $d=3$ sites, 
\begin{equation}
|\phi_0\rangle=|gg,n\rangle,\quad
|\phi_1\rangle=|T,n-1\rangle,\quad
|\phi_2\rangle=|ee,n-2\rangle,
\end{equation}
with $|T\rangle=(|eg\rangle+|ge\rangle)/\sqrt{2}$, and in this basis
\begin{equation}
\hat H^{(n)}=\begin{pmatrix}\varepsilon_0&\xi_0&0\\ \xi_0&\varepsilon_1&\xi_1\\ 0&\xi_1&\varepsilon_2\end{pmatrix},
\end{equation}
with $\varepsilon_0=\chi n^2-\Delta+J$, $\varepsilon_1=\chi(n-1)^2-J+2k$, $\varepsilon_2=\chi(n-2)^2+\Delta+J$, $\xi_0=g\sqrt{2n}$ and $\xi_1=g\sqrt{2(n-1)}$. For $n=1$ only the first two sites exist, and the block is the two-site chain of Sec.~\ref{sec:gp_closed}.

The chiral condition \eqref{eq:flat1}-\eqref{eq:flat2} becomes the line
\begin{equation}
\chi=2(k-J),\qquad \Delta=2\chi(n-1),
\end{equation}
on which $\varepsilon_0=\varepsilon_1=\varepsilon_2$. Each equality $\varepsilon_i=\varepsilon_j$ is a resonance between two bare configurations and defines a plane in the space $(\chi,\Delta,k-J)$; the chiral line is where the three planes meet, i.e.\ where $|gg,n\rangle$, $|T,n-1\rangle$ and $|ee,n-2\rangle$ are simultaneously resonant. The first condition is the same for every block and the second one depends on $n$, so a point of the line flattens a single block, except $\chi=\Delta=0$, $k=J$, which flattens all of them. The traceless block 
\begin{equation}
\hat h^{(n)}=\begin{pmatrix}0&\xi_0&0\\ \xi_0&0&\xi_1\\ 0&\xi_1&0\end{pmatrix},
\end{equation}
is the same at every point on the line. Its eigenvalues are $-\Omega$, $0$ and $+\Omega$, with $\Omega=\sqrt{\xi_0^2+\xi_1^2}=g\sqrt{4n-2}$, and its eigenvectors are
\begin{equation}
|E^\pm\rangle=\frac{|u\rangle\pm|\phi_1\rangle}{\sqrt{2}},\qquad
|Z\rangle=\frac{\xi_0|\phi_2\rangle-\xi_1|\phi_0\rangle}{\Omega},
\end{equation}
with $|u\rangle=(\xi_0|\phi_0\rangle+\xi_1|\phi_2\rangle)/\Omega$. The pair $\ket{E^\pm}$ is a chiral doublet, exchanged by $\hat P=\mathrm{diag}(1,-1,1)$, and $|Z\rangle$ is the zero mode of Sec.~\ref{sec:doublets}, as it has no weight on $|\phi_1\rangle$ and has eigenvalue 0. The protected set is
\begin{equation}
\mathcal P=\{(\cos\eta\cos\alpha,\ i\sin\eta,\ \cos\eta\sin\alpha)\}\cong\mathbb{RP}^2,
\end{equation}
which explicitly satisfies constraint \eqref{eq:coef_constraints}.

For $N=2$ the dissipator~\eqref{eq:Gamma_m} is $\hat\Gamma=\tfrac12\,\mathrm{diag}\big(\gamma n,\ \gamma(n-1)+p,\ \gamma(n-2)+2p\big)$. The non-Hermitian Hamiltonian of the block can also be diagonalized. On the line, its traceless part is $\hat h-i\,\text{diag}(\delta/2,0,-\delta/2)$: the middle site decays exactly at the mean rate, and the outer ones at rates shifted by $\pm\delta/2$. Its characteristic polynomial is
\begin{equation}\label{eq:cubic_N2}
    \mu^3+\left(\frac{\delta^2}{4}-\Omega^2\right)\mu+ig^2\delta=0,
\end{equation}
which only depends on $\delta$ and $\Omega$, and is therefore also the same along the whole line. To first order in $\delta$, its roots are
\begin{equation}\label{eq:mu_N2}
    \mu_\pm=\pm\Omega-\frac{i\delta}{8n-4},\qquad \mu_0=\frac{i\delta}{4n-2},
\end{equation}
which display the pairing $(\mu,-\mu^*)$ of Sec.~\ref{sec:gp_protection}, since the two members of the doublet decay at the same rate, and the zero mode is purely imaginary. At this order, the doublet decays faster, and its shift is half as large as that of the zero mode.

The tilt of the eigenvectors discussed in Sec.~\ref{sec:open_system} can also be made explicit. In the eigenbasis of $\hat h$, the dissipator couples the doublet to the zero mode with $|\mel{Z}{\hat\Gamma}{E^\pm}|=\delta\sqrt{2n(n-1)}/[2(2n-1)]$ (equal to $\delta/3$ for $n=2$), so the doublet (zero mode) of $\hat h$ acquires a component of order $\delta/\Omega$ along $\ket{Z}$ ($\ket{E^\pm}$). For the balanced state $\ket{u}$, the resulting ray infidelity is of order $\delta^2/4\Omega^2$, about $10^{-4}$ for the parameters used here. Since the traceless part of $\hat H_{\rm eff}$ is the same matrix at every point of the line, so is this residual. 

\begin{figure*}[t]
    \centering
\includegraphics[width=0.86\linewidth]{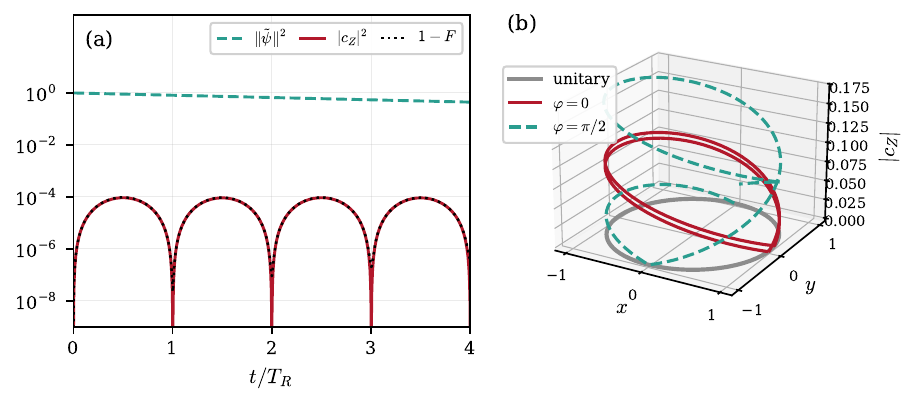}
    \caption{Deviation of the ray for $N=2$, $n=2$ on the chiral line, for the initial state $\ket{u}$. (a) Norm of the no-jump ket, weight on the zero mode, and ray infidelity $1-F$ with respect to the unitary evolution ($\gamma=0.1g$, $p=0.05g$). (b) Doublet Bloch coordinates, $x+iy=2c_+^*c_-/(|c_+|^2+|c_-|^2)$, and weight on the zero mode during two Rabi periods, for the unitary evolution and for the dissipative one with initial relative phase $\varphi$ between $\ket{E^\pm}$ (exaggerated $\delta=0.5g$).}
    \label{fig:ray}
\end{figure*}

Figure \hyperref[fig:ray]{\ref{fig:ray}(a)} shows this deviation for the initial state $\ket{u}\in \mathcal{P}$. The weight on the zero mode, $|c_Z|^2$, grows up to $\sim10^{-4}$ and returns to zero once per Rabi period, and it accounts for almost all of the ray infidelity, while the norm of the no-jump ket decays monotonically. The two members of the doublet remain equally populated, to machine precision, and $c_Z$ remains real, as required by Eq.~\eqref{eq:Pcal_eigenbasis}, consequently the state never leaves $\mathcal{P}$, which only requires $c_Z$ to be real, not to vanish. Figure \hyperref[fig:ray]{\ref{fig:ray}(b)} shows the trajectory in a set of coordinates defined by the two doublet states, with an exaggerated $\delta$ for visualization purposes. The unitary branch (gray) moves along the equator of the doublet Bloch sphere, while the dissipative branch (red) lifts toward the zero mode and comes back after each period. An initial relative phase $\varphi$ between $\ket{E^+}$ and $\ket{E^-}$ (dashed green) changes the size of the excursion, but the state remains in $\mathcal{P}$. Note that this relative phase also gives the initial state some weight on the tilted zero mode of $\hat H_{\rm eff}$, so $|c_Z|$ does not return to zero after one period, and it slowly grows, because the zero mode decays more slowly than the doublet. For $\varphi\neq0$ the excursion therefore repeats every $2T_R$ instead of every $T_R$, and a small part of it accumulates. In both cases the state never leaves $\mathcal{P}$, so the values of the phase are not affected.

\subsection{\texorpdfstring{States outside $\mathcal{P}$}{States outside P}} \label{sec:notP}

In practice, the geometric phase is computed numerically through the discrete Bargmann invariant \cite{Bargmann1964,Bhandari1988,Mukunda1993a}. Sampling the trajectory at times $0=t_0<t_1<\dots<t_M=t$,
\begin{equation}\label{eq:bargmann}
    \phi_u(t)=-\arg\left[\prod_{k=0}^{M-1}\braket{\psi(t_k)}{\psi(t_{k+1})}\,\braket{\psi(t)}{\psi(0)}\right],
\end{equation}
which is independent of the phases of the sampled kets, converges to Eq.~\eqref{eq:phi_u} as the time step goes to zero, and is ill defined only when $\braket{\psi(t)}{\psi(0)}=0$. Its closing factor is the conjugate of the overlap $z(t)=\braket{\psi(0)}{\psi(t)}$, which is computed for the kets $e^{-i\hat ht}\ket{\psi_0}$ (unitary branch, $z_u$) and $e^{-i(\hat h-i\hat\Gamma)t}\ket{\psi_0}/\|\cdot\|$ ($\ket{\psi_+}$ state, $z_g$), in the frame rotating with $\overline{\varepsilon}$. Its argument is the total phase, and removing the dynamical phase $\phi_{\rm dyn}=-\int_0^t\expval{\hat h}_{t'}dt'$ leaves $\tilde z=e^{-i\phi_{\rm dyn}}z$. The argument of $\tilde z$ is the geometric phase ($\phi_u$ or $\phi_g$), and vanishes where $z$ does. Those zeros are where the geometric phase is undefined and can jump by $\pi$.

On $\mathcal{P}$ the dynamical phase vanishes and $z(t)$ is real (Sec.~\ref{sec:gp_closed}), so $\tilde z=z$ and the phase is $0$ or $\pi$, changing only at the zeros of $z$.

For comparison, any balanced superposition of two eigenstates of $\hat h$ with energies $E_a$ and $E_b$ has
\begin{equation}\label{eq:zu_pair}
    \begin{aligned}
          z_u(t)&=\frac{1}{2}\left(e^{-iE_at}+e^{-iE_bt}\right)\\ &=e^{-i\overline{E}_{ab}t}\cos\left(\frac{E_b-E_a}{2}t\right),
    \end{aligned}
\end{equation}
with $\overline{E}_{ab}=(E_a+E_b)/2$. The prefactor is $e^{i\phi_{\rm dyn}}$, and the remaining real factor shows that the geometric phase of any balanced pair can only be $0$ or $\pi$ in the closed evolution, since the state moves along a great circle of the Bloch sphere of the pair. What the chiral doublet adds is $\overline{E}=0$, so that for $\ket{u}$ the overlap $z_u(t)=\cos(\Omega t)$ is real even with the dynamical phase included, and crosses the origin periodically. The balanced superposition of $\ket{E^-}$ and the zero mode $\ket{Z}$, not in $\mathcal{P}$, has $\overline{E}=-\Omega/2$, so $z_u(t)=e^{i\Omega t/2}\cos(\Omega t/2)$ traces a circle of radius $1/2$ through the origin.

\begin{figure}[t]
    \centering
    \includegraphics[width=\linewidth]{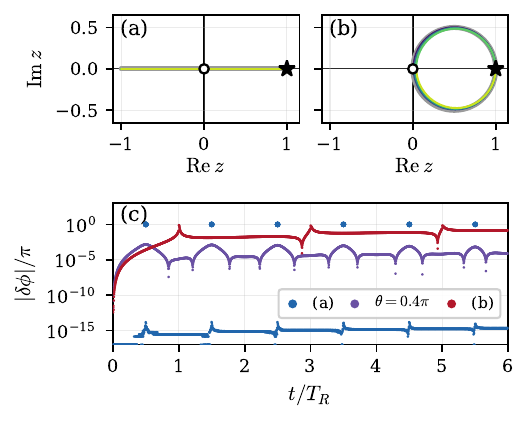}
    \caption{Overlap $z(t)$ for $N=2$, $n=2$ on the chiral line ($\gamma=0.1g$, $p=0.05g$), for (a) the balanced doublet state $\ket{u}\in\mathcal{P}$ and (b) the balanced superposition of $\ket{E^-}$ and $\ket{Z}$, not in $\mathcal{P}$. Gray: unitary branch; color: dissipative branch, shaded by Rabi cycle; both with the dynamical phase included, in the frame rotating with $\overline{\varepsilon}$. (c) $|\delta\phi|$ for the states of (a) and (b) and for the unbalanced doublet state with $\theta=0.4\pi$ of Eq.~\eqref{eq:doublet_family}. The isolated points of (a) at $|\delta\phi|=\pi$ are the windows of Sec.~\ref{sec:deviations}.}
    \label{fig:bargmann}
\end{figure}

Figure~\ref{fig:bargmann} compares the two states. Panels \hyperref[fig:bargmann]{(a)} and \hyperref[fig:bargmann]{(b)} show the overlap $z(t)$ in the complex plane for the unitary branch ($z_u$, gray) and the dissipative one ($z_g$, colored by Rabi cycle, $T_R=\pi/\Omega$). In panel \hyperref[fig:bargmann]{(a)}, for $\ket{u}\in\mathcal{P}$, both curves lie on the real axis: $z_u(t)=\cos\Omega t$ sweeps the segment $[-1,1]$ and crosses the origin once per $T_R$, and $z_g$ stays on the same segment, with its zeros displaced from those of $z_u$ as discussed in Sec.~\ref{sec:deviations}. Since the dynamical phase vanishes on $\mathcal{P}$, $\tilde z=z$ here, and the fact that the overlap is real is directly the statement that $\phi_u,\phi_g\in\{0,\pi\}$. In panel \hyperref[fig:bargmann]{(b)}, for $(\ket{E^-}+\ket{Z})/\sqrt{2}\notin\mathcal{P}$, the unitary overlap $z_u(t)=(1+e^{i\Omega t})/2$ is the circle of radius $1/2$ centered at $1/2$, which passes through the origin once per $2T_R$. The total phase winds continuously, and the geometric phase is quantized only after the dynamical phase $\phi_{\rm dyn}=\Omega t/2$ is removed, because a balanced pair of eigenstates moves along a great circle of its Bloch sphere. This restriction is a property of the geodesic, not of the chiral symmetry, and it does not survive dissipation. By Eq.~\eqref{eq:mu_N2}, the zero mode and $\ket{E^-}$ decay at different rates, so the superposition becomes unbalanced, with $|c_Z/c_-|^2\simeq e^{\delta t/2}$. To leading order the dissipative overlap is then $z_g\simeq(|c_-|e^{i\Omega t}+|c_Z|)/\sqrt{2}$: a circle whose radius shrinks and whose center moves, so that $z_g$ no longer passes through the origin. 

The state of Fig.~\hyperref[fig:bargmann]{\ref{fig:bargmann}(b)} leaves $\mathcal{P}$ by mixing two modes that decay at different rates. A state can also leave $\mathcal{P}$ without leaving the doublet, whose two members decay at the same rate. Consider the family
\begin{equation}\label{eq:doublet_family}
    \ket{\psi_0(\theta)}=\cos(\theta/2)\ket{E^+}+\sin(\theta/2)\ket{E^-},
\end{equation}
where $\theta=\pi/2$ is the balanced state $\ket{u}\in\mathcal{P}$. Restricted to the doublet, the dissipator reads
\begin{equation}\label{eq:Gamma_doublet}
    \hat\Gamma\big|_{\text{doublet}}=\Gamma_d\,\mathbb{I}+\frac{\delta}{4(2n-1)}\,\hat\sigma_x,
\end{equation}
in the basis $\{\ket{E^+},\ket{E^-}\}$. The two terms play different roles. The equal diagonal, a consequence of $\hat P\hat\Gamma\hat P=\hat\Gamma$, makes the two members of the doublet decay at the same rate. The $\hat\sigma_x$ term, instead, is a weak non-Hermitian pull toward a point of the equator of the doublet Bloch sphere. Since the unitary evolution is a rotation about the $\ket{E^+}$-$\ket{E^-}$ axis, its orbits are circles of constant latitude, and the attracting point lies on only one of them, the equator, which is $\mathcal{P}$ restricted to the doublet. Balanced states feel the pull tangentially and remain on the equator, for any relative phase, while any other latitude is slowly dragged away. 

Consequently, for $\theta\neq\pi/2$ the state is not in $\mathcal{P}$. Its phase takes values other than $0$ and $\pi$, already in the closed evolution, since the state moves along a circle of constant latitude that is not a great circle, and $\delta\phi$ is not restricted either (see Fig.~\hyperref[fig:bargmann]{\ref{fig:bargmann}(c)}). Since both members of the doublet decay at the same rate, $\delta\phi$ remains small. Sampled at multiples of the Rabi period $T_R$, it grows \textit{linearly} in time, at a small rate (of order $10^{-5}\pi$ per Rabi period for $\theta=0.4\pi$). For $\theta=\pi/2$, instead, $\delta\phi$ is exactly zero at most times (away from the windows discussed earlier). This is the same geometry found in the single-emitter case \cite{Zynda2026}, where robustness requires the unitary orbit to be the great circle that contains the attractor of the dissipative contraction.

Panel \hyperref[fig:bargmann]{(c)} compares $|\delta\phi|$ for three states: the state in $\mathcal{P}$ (blue), the balanced superposition $(\ket{E^-}+\ket{Z})/\sqrt{2}$ (red) and the unbalanced doublet state with $\theta=0.4\pi$ (violet). Initially the GPs of both branches coincide for all of them, but only the state in $\mathcal{P}$ keeps $\delta\phi=0$ (to machine precision), except in short windows where $\delta\phi=\pi$, as discussed in Sec.~\ref{sec:deviations}. For the other two states, $\delta\phi$ deviates immediately and remains nonzero throughout the evolution. It stays much smaller for the violet state than for the red one, because the two components of the violet state decay at the same rate, while those of the red state do not.

Here, a word of caution is in order. $\delta\phi=0$ alone is not evidence of protection. The state of $\mathcal{P}$ with populations $(1/6,2/3,1/6)$ used in Sec.~\ref{sec:gp_closed} has $z_u(t)\geq 1/3$. Its overlap never crosses zero, so $\phi_u$ and $\phi_g$ vanish identically and there is no phase to protect, even though its ray infidelity is about twenty times that of $\ket{u}$. Reporting $\phi_u$ together with $\delta\phi$ tells these cases apart.

\subsection{Scope of the protection}
\label{sec:scope}

It is worth stressing what the mechanism does \textit{not} protect. The GP is carried by a single eigenvector of $\hat \rho$, the no-jump branch. Quantities such as the entanglement between emitters depend instead on the full mixed state, i.e., on the average over all jump records. An emitter jump reveals which emitter decayed and destroys the collective coherence, whatever the symmetry of $\hat H_{\text{eff}}$, because $\hat H_{\text{eff}}$ is precisely the part of the dynamics that ignores the jumps. The symmetry does not prevent the decay; it only constrains the direction in which the surviving ray is dragged. The decay shows up in the eigenvalue that carries the GP, the no-jump probability, which goes to zero at long times. The protected phase is therefore that of a branch of decreasing weight, and the natural way to observe it is by postselecting the no-jump records, as in Refs.~\cite{Naghiloo2019, Barge2026}.

The exact reduction, Eq.~\eqref{eq:rank1}, relies on all jump operators lowering the excitation number. Pure dephasing ($\hat\sigma_z^{(i)}$) and thermal excitation ($\hat a^\dagger$, $\hat\sigma_+^{(i)}$) do not, and the initial block is no longer rank one, which is why these channels were not included in Eq.~\eqref{eq:lindblad}.

The symmetry argument, however, can be lifted to the full Lindbladian. Consider the antiunitary map $\Theta[\rho]=\hat P\rho^*\hat P$, with the complex conjugate taken in the basis of Fock states and $\hat\sigma_z^{(i)}$ eigenstates, in which the chain states $\ket{\phi_m}$ are real. All the jump operators above are real in this basis and change the number of excited emitters by $0$ or $\pm1$, so they satisfy $\hat P\hat L_j\hat P=\pm\hat L_j$. Each dissipator is quadratic in $\hat L_j$, so $\Theta$ commutes with the dissipative part of the master equation. The Hamiltonian is also real, and in each chiral block it reads $\hat H=\overline{\varepsilon}\,\mathbb{I}+\hat h$, with $\overline{\varepsilon}$ the mean on-site energy of the block (Sec.~\ref{sec:chiral}). $\Theta$ commutes with the evolution generated by $\hat h$: $\hat P$ reverses the sign of $\hat h$, Eq.~\eqref{eq:parity_anticommutation}, and the complex conjugation reverses it back. The phase $e^{-i\overline{\varepsilon}t}$, instead, is reversed by the complex conjugation and left unchanged by $\hat P$. It is a global phase within a block, but between two blocks it multiplies the coherences by $e^{-i(\overline{\varepsilon}_a-\overline{\varepsilon}_b)t}$. Therefore, $\Theta$ commutes with the dynamics of a block as long as that block and every block that feeds population into it are chiral, and $\rho$ has no coherences between blocks with different $\overline{\varepsilon}$. These channels never create coherences between different excitation numbers. When all emitters are identical, with equal couplings and equal rates, a permutation-symmetric initial state also remains permutation-symmetric, which rules out coherences between sectors of different total spin. A state with $\Theta[\rho(0)]=\rho(0)$ then remains symmetric in those blocks: there, $\hat Q\rho\hat Q^\dagger$ is a real symmetric matrix, and its eigenvectors stay in $\mathcal{P}$.

Pure dephasing with homogeneous rates does not change the excitation number, so it only requires the initial block to be chiral (the lower blocks, reached by decay, never feed back into it). Thermal excitation connects the blocks in both directions, so population that decays out of the initial block can return to it, and all blocks must then be chiral simultaneously; this restricts the chiral condition to the point $\chi=\Delta=0$, $k=J$, i.e., on resonance, with no Kerr nonlinearity and equal Ising and dipole couplings. A detailed study of these channels is left for future work.

The same argument shows what happens when the emitters are not identical. Different rates or couplings break the permutation symmetry and create coherences between spin sectors, whose mean energies differ by $2k[S(S+1)-S'(S'+1)]$, Eq.~\eqref{eq:on_site_energy}. For $k\neq0$ this breaks the protection. For $k=0$, instead, all spin sectors of a block have the same mean energy, and the reduction to spin sectors is not even needed: in the basis of individual configurations the on-site energies depend only on the number of excited emitters, and the light-matter term is still the only one that changes it. The protection then survives inhomogeneous light-matter couplings $g_i$, decay rates and dephasing rates, but not inhomogeneous emitter frequencies, which make the on-site energies depend on which emitters are excited. This was checked
numerically.

\section{Conclusions}\label{sec:conclusions}

The geometric phase of the Jaynes-Cummings model had been observed to be robust against dissipation on resonance, without a structural explanation. This work has shown that the robustness comes from a chiral symmetry of the Hamiltonian, and that the same mechanism protects the geometric phase in the dissipative nonlinear Tavis-Cummings model for any number of emitters. This symmetry is something to be tuned rather than a given property of the model, and it does not protect every state, only those prepared within a particular family.

The symmetry comes from the structure of the model. Each sector with a fixed number of excitations and a fixed total spin behaves like a chain, in which the exchange between light and matter connects neighboring sites and every other term only sets the bare energy of each site. These energies depend quadratically on the number of excited emitters, so two conditions on the parameters are enough to make them all equal, for any number of emitters and in every spin sector. One relates the Kerr nonlinearity to the difference between the Ising and dipole couplings, and the other fixes the detuning. For two emitters, the detuning condition has to be met about ten times more precisely than the other one. Physically, the two conditions mean that all the bare configurations of the sector are on resonance at the same time, which for a single emitter is just the usual resonance condition of the nonlinear Jaynes-Cummings model. Since the detuning condition depends on the number of excitations, in general it selects a single excitation block, the one of the initial state. This would not work with nearest-neighbor interactions between the emitters, because it is their all-to-all character that makes them depend only on the number of excited emitters.

The protected family is formed by the states whose amplitudes are real on the sites with an even number of excited emitters and imaginary on the others. The evolution never takes a state out of this family, and the overlap between any two of its states is real, so the geometric phase can only be 0 or $\pi$, and it changes only when the state goes through one orthogonal to the initial one. For a zero-temperature environment, the excitation block of the initial state evolves exactly under a non-Hermitian Hamiltonian. Its dissipative part only depends on how many excitations are in the cavity and in the emitters, so it respects the symmetry, and the family is still invariant. The open evolution then has the same two possible values of the phase as the closed one. For a state on a single doublet, the two phases coincide at all times except in short intervals around each jump, because the environment advances or delays the moment at which the state becomes orthogonal to the initial one. With weight on several modes it can also remove some of the zero crossings, but the phase remains binary. In the two-site case this shift is of first order in the difference between the decay rates of the cavity and the emitters, and when the two rates are equal the open and closed rays coincide exactly. With more sites the environment also deforms the path, always inside the family, and for the balanced state of the highest doublet this deformation stays small as the number of emitters grows.

This protection is specific to the geometric phase. The state still decays and becomes mixed, and quantities that depend on the whole density matrix, such as the entanglement between the emitters, are not protected.

The two-emitter case, where the chain has three sites, makes all of this visible. The chain has a single chiral doublet and a zero mode, and dissipation tilts the balanced state slightly toward the zero mode and back once per Rabi period, without taking it out of the protected family. For states of the family, the overlap that defines the geometric phase stays on the real axis of the complex plane, in the open evolution as well as in the closed one. Outside the family the picture changes. A balanced superposition of a doublet state and the zero mode has a binary phase in the closed evolution, but only because it moves along a great circle. Its two components decay at different rates, so in the open evolution the phase drifts away from $0$ and $\pi$. An unbalanced superposition of the two doublet states does not have a binary phase even without the environment, and the difference between its open and closed phases is small but grows steadily in time. The same example also shows that a vanishing difference between the open and closed phases is not enough to claim protection. Some states of the family never become orthogonal to the initial one, and their phase is simply zero at all times.

Some questions remain open. Pure dephasing and thermal excitation were left out because they break the reduction to a non-Hermitian evolution. The symmetry argument can still be extended to the full master equation, which shows that the eigenvectors of $\rho$ stay in the protected family, and suggests that the phase stays binary in those cases as well, but thermal excitation connects the excitation blocks in both directions, and all of them must then be chiral at once. This only happens on resonance, without Kerr nonlinearity and with equal Ising and dipole couplings. The same argument shows that, without dipole coupling ($k=0$), the protection survives inhomogeneous light-matter couplings, decay rates and dephasing rates, but not inhomogeneous emitter frequencies. Another open question is how to realize uniform all-to-all couplings between more than two emitters in an actual device. Finally, since the phase is exactly binary only on the chiral condition, and away from it $\delta\phi$ grows linearly with the detuning, the geometric phase could be used to check that the system has been tuned to the chiral condition, which is the first requirement for taking advantage of the protection, and a necessary step before considering any application to geometric quantum gates.

\section*{Data availability}
The scripts used to produce the numerical results and figures of this work are available at \cite{githubAli}.

\section*{Acknowledgments}
A. Martin Zynda thanks Agustin Agote and Maximiliano Murgia for their helpful insights and discussions. All authors thank the Consejo Nacional de Investigaciones Científicas y Técnicas (CONICET) and the Universidad de Buenos Aires (UBA) for financial support.

\appendix

\section{\texorpdfstring{Action of Hamiltonian on the $\ket{\phi_m}$ states}{Action of Hamiltonian on the chain states}}\label{app:hamiltonian_action}

In the basis $\ket{\phi_m} = \ket{S,M,n-m}$, with $m=M+N/2$, the Hamiltonian acquires a tridiagonal form. The state $\ket{\phi_m}$ actually depends on $n$ and $S$, but they are fixed so they are omitted to simplify the notation.

The two free terms are $H_0=\Delta \hat S_z+\chi (\hat a^\dagger \hat a)^2$. These are trivial, and give

\begin{equation}
    \begin{aligned}
        \bra{\phi_{m'}} & H_0 \ket{\phi_m}  =\delta_{m,m'}(\Delta M + \chi N_{ph}^2 ) \\
        & = \delta_{m,m'}\left(\Delta\left(m-\frac{N}{2}\right) + \chi(n-m)^2\right).
    \end{aligned}
\end{equation}

These terms only act on the diagonal and contribute to the on-site energy of the bare states.

To treat the all-to-all Ising term $J\sum_{i<j}\hat \sigma_z^{(i)} \hat \sigma_z^{(j)}$, rewrite the sum to run over $i\neq j$, and then isolate the $i=j$ terms to arrive at

\begin{equation}
    \frac{1}{2}\sum_{i,j}\hat \sigma_z^{(i)} \hat \sigma_z^{(j)} - \frac{1}{2}\sum_{i}\hat \sigma_z^{(i)} \hat \sigma_z^{(i)} = 2 \hat S_z \hat S_z - \frac{N}{2},
\end{equation}
from which it is immediate that this term also acts only on the diagonal and can be rewritten as

\begin{equation}
    \begin{aligned}
        J\sum_{i<j}\hat \sigma_z^{(i)} \hat \sigma_z^{(j)} & = J\left(2M^2-\frac{N}{2}\right) \\& = \frac{J}{2}\left[ (2m-N)^2 - N\right].
    \end{aligned}
\end{equation}

Next the dipole-dipole term $2k\sum_{i<j}\hat \sigma_+^{(i)} \hat \sigma_-^{(j)} +\text{h.c.}$.
Similarly, as with the Ising term, and using that $\sum_{i<j}(\hat\sigma_+^{(i)}\hat\sigma_-^{(j)}+\text{h.c.})=\sum_{i\neq j}\hat\sigma_+^{(i)}\hat\sigma_-^{(j)}$, one arrives at

\begin{equation}
    \begin{aligned}
        2k&\left(\sum_{i,j}\hat \sigma_+^{(i)}\hat\sigma_-^{(j)}-\sum_i\hat\sigma_+^{(i)}\hat\sigma_-^{(i)}\right) = 2k\left(\hat S_+ \hat S_- - \hat N_{at}\right) \\
        & = 2k\left(S(S+1)-M^2-\frac{N}{2}\right) \\
        & = 2k\left(S(S+1)-\left(m-\frac{N}{2}\right)^2-\frac{N}{2}\right).
    \end{aligned}
\end{equation}

This term only contributes to the diagonal, and is zero elsewhere.

Adding the four diagonal contributions, $\Delta M+\chi(n-m)^2+J(2M^2-N/2)+2k(S(S+1)-M^2-N/2)$, with $M=m-N/2$, and collecting the powers of $m$,
gives the on-site energy \eqref{eq:on_site_energy}.

For the interaction terms $g(\hat a \hat S_+ + \hat a^\dagger \hat S_- )$, recalling that $\hat S_\pm \ket{S,M} = \sqrt{S(S+1)-M(M\pm1)}\ket{S,M\pm1}$ and $\hat a \ket{n} = \sqrt{n}\ket{n-1}$, it is immediate to see that

\begin{equation}
    \begin{aligned}
        \bra{\phi_{m+1}} g & \hat a \hat S_+\ket{\phi_m} \equiv \xi_m \\
        & = g\sqrt{(S-M)(S+M+1)(n-m)} ,
    \end{aligned}
\end{equation}
which, with $M=m-N/2$, is Eq.~\eqref{eq:hopping}.

This term is the only one outside the diagonal and only connects neighboring sites.

\section{Non-Hermitian Hamiltonian approach}\label{app:nonHermitian}

This appendix gives the details of the projection of the master equation onto the excitation blocks. The resulting structure is triangular: each block only depends on itself and on the block with one more excitation in each index. It is shown that the master equation for $T=0$ can be solved, and that the initial condition sector $n_0$ follows an exact non-Hermitian evolution given by Eq.~\eqref{eq:initial_block} and \eqref{eq:rank1}.

Its structure becomes transparent in terms of the excitation-number operator
$\hat N=\hat a^\dagger\hat a+\sum_k\hat\sigma_+^{(k)}\hat\sigma_-^{(k)}$. The Hamiltonian
conserves it, $[\hat H,\hat N]=0$, and so does $\hat\Gamma$, so $\hat H_{\text{eff}}$ is
block-diagonal. Every jump operator instead removes exactly one excitation,
$[\hat N,\hat L_j]=-\hat L_j$, which implies $\hat\Pi_n\hat L_j=\hat L_j\hat\Pi_{n+1}$, where
$\hat\Pi_n$ projects onto the $n$-excitation subspace. Defining
$\rho_{nn'}=\hat\Pi_n\hat\rho\,\hat\Pi_{n'}$,
$H^{(n)}_{\text{eff}}=\hat\Pi_n\hat H_{\text{eff}}\hat\Pi_n$ and
$L_j^{(n)}=\hat\Pi_{n-1}\hat L_j\hat\Pi_n$, which maps the $n$-excitation block to the
$(n-1)$-excitation block, the projected master equation reads
\begin{equation}\label{eq:lindblad_projection1}
    \begin{aligned}
    \dot{\rho}_{nn'} &= -i\left(H^{(n)}_{\text{eff}}\rho_{nn'}
        - \rho_{nn'}H^{(n')\dagger}_{\text{eff}}\right) \\
    &\quad + \sum_j L_j^{(n+1)}\rho_{n+1,n'+1}L_j^{(n'+1)\dagger}
    \end{aligned}
\end{equation}

The first term generates non-Hermitian evolution within each block, while the second acts
as a source that feeds $\rho_{nn'}$ from $\rho_{n+1,n'+1}$, i.e.\ from the blocks with one
more excitation. The dynamics is therefore a one-way cascade, with two consequences.
First, the off-diagonal blocks ($n\neq n'$) are fed only by other off-diagonal blocks. If
the initial state has a well-defined number of excitations, they vanish at $t=0$ and remain
zero, so $\hat\rho(t)$ is block-diagonal at all times.
Second, let the initial state lie in the block with $n_0$ excitations. All blocks with
$n>n_0$ are initially empty and, having no source, remain empty. This is where the $T=0$
environment enters: since all jumps lower the excitation number, population can never
return above $n_0$. Each lower diagonal block $\rho_n\equiv\rho_{nn}$ then obeys a
differential Lyapunov equation sourced by $\rho_{n+1}$, and the cascade can be solved
recursively in closed form.

For the initial block the source vanishes, and
\begin{equation}
    \rho_{n_0}(t)=e^{-i\hat H_{\text{eff}}t}\ket{\psi_0}\bra{\psi_0}e^{i\hat H_{\text{eff}}^\dagger t}=\ket{\tilde\psi(t)}\bra{\tilde\psi(t)},
\end{equation}
which is Eq.~\eqref{eq:rank1}. Its trace, $\|\tilde\psi(t)\|^2$, is the probability that no excitation has been lost, and decreases as
$\frac{d}{dt}\|\tilde\psi\|^2=-2\bra{\tilde\psi}\hat\Gamma\ket{\tilde\psi}$. The remaining eigenvalues of $\hat\rho(t)$ belong to the lower blocks.

\section{Open evolution of the two-site chain}\label{app:two_site}

This appendix presents the derivation of Eq.~\eqref{eq:d2_flow}. Consider a block with $d=2$ sites, $\ket{\phi_0}$ and $\ket{\phi_1}$, which is the case of a single emitter, or 
of the single-excitation block $n=1$ for any $N$. In this basis, $\hat\sigma_z=\text{diag}(+1,-1)$ and $\hat\sigma_x$ denote the diagonal and off-diagonal Pauli matrices.

Under the chiral condition, from Eq.~\eqref{eq:Gamma_m}, the dissipator is diagonal with
\begin{equation}
    \hat\Gamma_0=\frac{\gamma n}{2},\qquad \hat\Gamma_1=\frac{\gamma(n-1)+p}{2},
\end{equation}
so that $\hat\Gamma=\overline{\Gamma}\,\mathbb{I}+\tfrac{1}{4}\delta\,\hat\sigma_z$, with $\overline{\Gamma}=(\hat\Gamma_0+\hat\Gamma_1)/2$,
and the on-site energies are equal, so that
\begin{equation}
    \begin{aligned}
        &\hat H_{\text{eff}}=\left(\overline{\varepsilon}-i\overline{\Gamma}\right)\mathbb{I}+\hat K,\\ & 
        \hat K=\xi_0\hat\sigma_x-i\frac{\delta}{4}\,\hat\sigma_z=\begin{pmatrix}-i\frac{\delta}{4} & \xi_0\\ \xi_0 & i\frac{\delta}{4}\end{pmatrix}.
    \end{aligned}
\end{equation}
The term proportional to the identity only contributes a global phase $e^{-i\overline{\varepsilon}t}$ and a global decay $e^{-\overline{\Gamma}t}$, 
which do not change the ray, so the state can be evolved with $\dot\psi=-i\hat K\psi$.

For $d=2$, the condition $\hat P\psi=\psi^*$ means that the amplitude on $\ket{\phi_0}$ is real and the one on 
$\ket{\phi_1}$ is imaginary. The (unnormalized) state is therefore written as
\begin{equation}
    \psi=\begin{pmatrix}x\\ iy\end{pmatrix},\qquad x,y\in\mathbb{R}.
\end{equation}
Applying $\hat K$
\begin{equation}
    \dot\psi=-i\hat K\psi=\begin{pmatrix}\xi_0 y-\frac{\delta}{4}x\\ i(\frac{\delta}{4}y-\xi_0 x)\end{pmatrix},
\end{equation}
the first component is real and the second one is imaginary, so the ansatz is preserved: the state remains in $\mathcal{P}$, as guaranteed by 
Eq.~\eqref{eq:nhH_parity}. The two real equations are
\begin{equation}\label{eq:xy_flow}
    \dot x=\xi_0 y-\frac{\delta}{4}x,\qquad \dot y=\frac{\delta}{4}y-\xi_0 x.
\end{equation}
Writing $x=r\cos\alpha$ and $y=r\sin\alpha$, the angle evolves as 
\begin{equation}
    \dot\alpha=-\xi_0+\frac{\delta}{4}\sin2\alpha.
\end{equation}
 The radial part, $\dot r/r=(x\dot x+y\dot y)/r^2=-\frac{\delta}{4}\cos2\alpha$, oscillates in sign, but $r$ is the norm of
the state evolved with $\hat K$ only. The norm of the physical no-jump ket, $\tilde r=e^{-\overline{\Gamma}t}r$, also includes the global decay, and
obeys
\begin{equation}
    \begin{aligned}
        \frac{\dot{\tilde r}}{\tilde r} & =-\overline{\Gamma}-\frac{\delta}{4}\cos2\alpha\leq-\overline{\Gamma}+|\frac{\delta}{4}|\\ &=-\min(\hat\Gamma_0,\hat\Gamma_1)\leq0,
    \end{aligned}
\end{equation}
or, equivalently, $d\tilde r^2/dt=-2(\hat\Gamma_0\tilde x^2+\hat\Gamma_1\tilde y^2)=-2\bra{\tilde\psi}\hat\Gamma\ket{\tilde\psi}$. The term
$-\frac{\delta}{4}\cos2\alpha$ only modulates the decay rate, which is larger when the state is mostly on the site with the larger escape rate; the survival
probability never grows. In any case, the norm does not affect the ray, and it is removed by the normalization of the GP-carrying state $\ket{\psi_+}$.

For $\delta=0$ the unitary evolution, $\alpha(t)=\alpha_0-\xi_0 t$, is
recovered. For $\delta\neq0$ the state moves along the same circle of
$\mathcal{P}$ with a non-uniform angular velocity; the shift of the
zero crossings and the period are computed in Sec.~\ref{sec:deviations}. Writing the
ansatz as $(\cos\alpha,-i\sin\alpha)$, as in Sec.~\ref{sec:gp_closed}, is equivalent
to $\alpha\to-\alpha$ and gives
$\dot\alpha=\xi_0+\frac{\delta}{4}\sin2\alpha$, which is Eq.~\eqref{eq:d2_flow}.

\medskip
\newpage
\bibliography{zbibliografia.bib}

\end{document}